\documentclass[12pt]{article}
\usepackage[english]{babel}
\usepackage[T1]{fontenc}
\usepackage{mathtools} % \coloneqq
\usepackage{amsmath}
\usepackage{amssymb}
\usepackage{amsthm}
\usepackage{mathptmx}
\usepackage{mathrsfs}
\usepackage{bm}
\usepackage{graphicx}
\usepackage{xcolor}
\usepackage{float}
\usepackage{url}
\usepackage{indentfirst}
\usepackage{microtype}
\usepackage{authblk}
\usepackage{booktabs}
\usepackage{array}
\usepackage{tikz}
\usetikzlibrary{positioning,arrows.meta,calc}
\usepackage{geometry}
\newif\ifmarks
\markstrue
\definecolor{ChgTeal}{RGB}{0,120,140}
\definecolor{TodoOrange}{RGB}{215,95,0}

\theoremstyle{plain}                 % ADDED (revision)
\newtheorem{proposition}{Proposition}
\theoremstyle{remark}

\newcommand{\iA}{0}
\newcommand{\iB}{1}
\newcommand{\iC}{2}
\newcommand{\ehlaelso}{\lambda_{\iA\iA}}
\newcommand{\ehlamasodik}{\lambda_{\iA\iB}}
\newcommand{\ehlaharmadik}{\lambda_{\iA\iC}}
\newcommand{\ehlanegyedik}{\lambda_{\iB\iA}}
\newcommand{\ehlaotodik}{\lambda_{\iB\iB}}
\newcommand{\ehlahatodik}{\lambda_{\iB\iC}}
\newcommand{\ehlahetedik}{\lambda_{\iC\iA}}
\newcommand{\ehlanyolcadik}{\lambda_{\iC\iB}}
\newcommand{\ehlakilencedik}{\lambda_{\iC\iC}}
\newcommand{\LamAB}{\Lambda_{\iA\iB}}
\newcommand{\LamAC}{\Lambda_{\iA\iC}}
\newcommand{\LamBC}{\Lambda_{\iB\iC}}
\newcommand{\fix}[1]{#1}  % kept for the notation macros below; no colour
\newcommand{\lsAB}{\fix{\hat{\lambda}_{\iA\iB}}}  \newcommand{\lsAC}{\fix{\hat{\lambda}_{\iA\iC}}}  \newcommand{\lsBC}{\fix{\hat{\lambda}_{\iB\iC}}}
\newcommand{\laAB}{\fix{\check{\lambda}_{\iA\iB}}} \newcommand{\laAC}{\fix{\check{\lambda}_{\iA\iC}}} \newcommand{\laBC}{\fix{\check{\lambda}_{\iB\iC}}}
\newcommand{\ks}{\fix{\hat{\kappa}}} \newcommand{\ka}{\fix{\check{\kappa}}} \newcommand{\Lams}{\fix{\hat{\Lambda}}}

\newcommand{\ehkaelso}{\kappa_{11}}
\newcommand{\ehkamasodik}{\kappa_{12}}
\newcommand{\ehkaharmadik}{\kappa_{21}}
\newcommand{\ehkanegyedik}{\kappa_{22}}

\newcommand{\lth}{\lambda_{\mathrm{th}}}
\newcommand{\ly}{\lambda_{y}}
\newcommand{\tym}{\tau_{y,\mathrm{mod}}}
\newcommand{\lym}{\ell^2_{y,\mathrm{mod}}}
\newcommand{\lYm}{\ell^2_{Y,\mathrm{mod}}}
\newcommand{\Khc}{K_{\mathrm{hc}}}

\date{today}

\title{Universality and classification of heat conduction equations: general internal variables with a constitutive heat flux}
\author[1,2,4]{R. Somogyfoki}
\author[1,3,4]{P. Ván}
\affil[1]{Department of Theoretical Physics, Institute of Particle and Nuclear Physics, HUN-REN Wigner Research Centre for Physics, Konkoly Thege Miklós út 29-33, Budapest H-1525, Hungary}
\affil[2]{ELTE Doctoral School of Physics, Eötvös Loránd University, Pázmány Péter stny. 1/A, Budapest 1117, Hungary}
\affil[3]{Department of Energy Engineering, Faculty of Mechanical Engineering, Budapest University of Technology and Economics, Műegyetem rkp. 3, Budapest 1111, Hungary}
\affil[4]{Montavid Thermodynamic Research Group, Budapest, Hungary}

\begin{document}
\maketitle
\begin{abstract}
Heat conduction equations beyond the Fourier law were introduced one by one, from kinetic theory, by analogy or from particular microstructures. If their common background is the Second Law, many of them should belong to one family, independently of the mechanism. We explore this universality in nonequilibrium thermodynamics with internal variables, where the heat flux and the entropy current are constitutive quantities, since they provide the generality, and the Ny\'iri multipliers of the entropy current make the solution of the entropy inequality constructive. In one spatial dimension the Fourier, Maxwell--Cattaneo--Vernotte, Guyer--Krumhansl, Jeffreys, Green--Naghdi, Quintanilla, Burgers type and ballistic-conductive equations are restrictions of a single conductivity matrix. No reciprocity relations are assumed, the role of the Onsager and Casimir type symmetries is clarified, and the consequences of the emergent hierarchical structure are explored. Representations are introduced that may resolve degeneracies. The classification distinguishes restrictions of the coefficients from reductions of the state space, embeds the hyperbolic equations of Extended Thermodynamics, counts the independent coefficients of the heat flux and of the temperature equations, and while stating what temperature histories can identify, also indicates what the remaining degeneracies require.
\end{abstract}

\section{Introduction}

Non-Fourier heat conduction is a test ground of nonequilibrium thermodynamics: several models exist, with very different justifications, and thermodynamic compatibility is a common requirement \cite{kovacs2024heat,kovacs2018thermodynamical,rukolaine2014unphysical,fabrizio2014stability}. The hierarchical structure of heat conduction equations was recognized in \cite{VanEta15a}: there the heat flux $q$ and the flux of the heat flux $Q$ are thermodynamic state variables, and the entropy current is constructed with current multipliers. In \cite{somogyfoki2025thermodynamics} this third-order theory was analysed with all cross-couplings that are allowed in isotropic materials \cite{fama2021generalized}, and its special cases were identified. One observation of \cite{somogyfoki2025thermodynamics} was that several known heat conduction equations are obtained only in degenerate forms: in the Jeffreys, Burgers and Quintanilla type equations and also in the case of Extended Thermodynamics the coefficients are not independent, because the evolution equations factorize. It was conjectured there that the reason is the particular choice of the vectorial state variable as the heat flux, and that a general vectorial internal variable, with the heat flux as a constitutive quantity, removes the degeneracy \cite{van2012universality,ciancio2019derivation}.

Rate-type heat conduction equations are also derived in other thermodynamic frameworks. Giorgi, Morro and Zullo obtained the Jeffreys, Green--Naghdi, Quintanilla, Burgers and a linear second-order equation from the Clausius--Duhem inequality with a constitutive entropy production, and analysed their stability by the Routh--Hurwitz criteria \cite{giorgi2024modeling,giorgi2026nonlinear}; there the thermodynamic consistency does not fix the sign of the relaxation time and does not guarantee stability, because the free energy is not required to be a convex function of the state. For the Moore--Gibson--Thompson (Quintanilla) equation the exponential stability threshold is known from the theory of the parent equation \cite{kaltenbacher2011wellposedness,quintanilla2019moore,conti2020thermoelasticity,pellicer2020uniqueness}, and for the Taylor expansions of the dual-phase-lag model the stability and the thermodynamic restrictions were analysed separately \cite{quintanilla2006note,quintanilla2007qualitative,amendola2016second,fabrizio2017stability}. The Jeffreys type equation with independent relaxation and retardation times is classical, but it was suggested by analogy, without a thermodynamic background \cite{joseph1989heat}. It was recently derived as the effective equation of heterogeneous materials, together with a third-order spatial derivative of the temperature \cite{kovacs2026origin}.

In nonequilibrium thermodynamics with internal variables the evolution equations are not postulated, they are constructed from the Second Law. The evolution equations of the internal variables are constitutive, as is the entropy current: it is not the classical one but contains the Ny\'iri multipliers \cite{nyiri1991entropy}, therefore the emerging evolution equations are balance-like, but their fluxes and sources depend on gradients, and the resulting system is weakly nonlocal and generically parabolic \cite{van2012universality, berezovski2017internal}.

In Extended Thermodynamics, both in the Rational branch (RET) \cite{muller1998rational} and in the Irreversible one (EIT) \cite{jou1992extended} the balance structure is postulated. In RET the field equations are balance laws with local constitutive functions, and they are symmetric hyperbolic. In EIT the dissipative fluxes are state variables as well, but their evolution equations are made compatible with the Second Law through a generalized entropy and entropy flux exploiting the postulated flux hierarchy \cite{jou2016constitutive,lebon1998weakly,cimmelli2014entropy}. The relation between thermodynamics with internal variables (TIV) and the local hyperbolic theories, RET and EIT, is asymmetric. Two relations of models are distinguished in this paper (Section \ref{sec:special}): a \emph{restriction} sets coefficients, or combinations of them, to zero in the same state space and gives an exact special case, while a \emph{reduction} removes a variable from the state space and gives an approximation for processes that are slow compared to the relaxation time of the removed variable. On the one hand, the evolution equations of the local hyperbolic theories are restrictions of the TIV theory: if the coefficients of the gradient terms vanish, the Second Law itself enforces antisymmetric cross-couplings, and if, in addition, the heat flux has no direct Fourier part and the tensorial variable does not enter it, the equations are symmetric hyperbolic with relaxation (Section \ref{sec:ET}). On the other hand, parabolic equations are obtained from the local hyperbolic systems only by reductions \cite{Rug12a}; e.g. the Guyer--Krumhansl equation is obtained from the hierarchy of fluxes by neglecting the relaxation time of the flux of the heat flux \cite{jou2016constitutive}, while here it is an exact special case, obtained by a restriction, and in the weakly nonlocal version of EIT it is obtained directly \cite{lebon1998weakly}.

In this paper the vectorial state variable is a general internal variable $y^i$ and the tensorial one is $Y^{ij}$; the heat flux is constitutive. The detailed investigation is restricted to rigid heat conductors, to linear constitutive functions and to one spatial dimension. In this case the elimination of the internal variables gives a single rate equation of the heat flux, the \emph{heat flux equation}, and the elimination of the heat flux with the balance of internal energy gives the \emph{temperature equation} (Section \ref{sec:rateform}). The heat flux equation and its restrictions form the \emph{family} of heat conduction equations that is classified here. A member is degenerate if its coefficients are not independent. The degeneracy is counted on two levels, for the heat flux equation and for the corresponding temperature equation; the two counts can differ, because the balance of internal energy turns the spatial derivatives of the heat flux into time derivatives of the temperature gradient. The thermodynamic conditions, the concavity of the entropy and the nonnegativity of the entropy production, are used here through the restrictions that they impose on the coefficients of the evolution equations. The main results concern the structure of the heat conduction equations:
\begin{enumerate}
    \item If the tensorial variable does not enter the heat flux directly, the theory is the superposition of a direct Fourier channel and of the $(q,Q)$ theory of \cite{somogyfoki2025thermodynamics} (Proposition \ref{prop:channels}).
    \item Consequently the Jeffreys equation, which was degenerate in the $(q,Q)$ theory, is obtained with independent coefficients, the Guyer--Krumhansl--Jeffreys equation is degenerate on the level of the heat flux equation, but not on the level of the temperature equation, and the Burgers and Quintanilla type equations remain degenerate as heat flux equations, as in the $(q,Q)$ theory. As temperature equations, however, Burgers and Moore--Gibson--Thompson type equations are obtained with independent coefficients (Sections \ref{sec:ET} and \ref{sec:GN}).
    The ratio of the Jeffreys time constants is determined by the symmetric and antisymmetric parts of the cross-coupling of the heat flux and the internal variable.
    \item The vanishing relaxation of the vectorial variable gives Green--Naghdi type equations; the degenerate Quintanilla equation of \cite{somogyfoki2025thermodynamics} is identified as the critical case of the Moore--Gibson--Thompson stability threshold, and for the nondegenerate equation on the level of the temperature equation the threshold follows from the Second Law.
    \item The third-order spatial derivative of the temperature of \cite{kovacs2026origin} appears with a sign fixed by the Second Law, e.g. in the heat flux equation in the local limit (Section \ref{sec:ET}), and in the temperature equation already for the Guyer--Krumhansl--Jeffreys equation (Section \ref{sec:Khc}).
    \item The Second Law bounds the product of the coupling strengths of the internal variables from below, and the diffusion coefficient of the heat flux may be negative.
    \item The special cases, their relations and their degeneracies on the two levels are summarized in a table and in a diagram.
\end{enumerate}
The stability of the homogeneous equilibrium of the general theory and of its special cases is a separate question, which will be treated in a forthcoming work.

The paper is organized as follows. Section \ref{sec:background} summarizes the thermodynamic background. Section \ref{one-dim-section} gives the one-dimensional equations, the thermodynamic restrictions, the transport and rate forms, the physical coefficients and the parallel channel structure. Section \ref{sec:special} treats the special cases, Section \ref{sec:hierarchy} their classification and relations, and Section \ref{sec:discussion} the discussion. The longer calculations are collected in Appendix \ref{appendix_forms}.

\section{Thermodynamic background}\label{sec:background}

The thermodynamic state space is spanned by the specific internal energy $e$, a vectorial internal variable $y^i$ and a second-order tensorial internal variable $Y^{ij}$. Contrary to \cite{somogyfoki2025thermodynamics}, the heat flux $q^i$ is not a state variable but a constitutive quantity. In the case of a rigid heat conductor, the balance of internal energy reads
\begin{equation}\label{en_bal}
    \rho \dot e + \partial_i q^i = 0,
\end{equation}
where $\rho$ is the mass density and the dot denotes the substantial time derivative. The entropy density is expanded up to second order in the internal variables, in a quadratic form, as it is the simplest functional realization of thermodynamic stability in the internal variables \cite{machlup1953fluctuations,gyarmati1977wave}:
\begin{equation}\label{stat_eos}
    s(e,y^k,Y^{kl})  =  s^{(eq)}(e) - \frac{1}{2\rho} y^i m_{ij} y^j - \frac{1}{2\rho} Y^{ij} M_{jilk}Y^{kl}.
\end{equation}
As we want the entropy function to be concave, the thermodynamic inductivities $m_{ij}$ and $M_{jilk}$ are constant and positive definite, and $c_v = \mathrm{d}e/\mathrm{d}T > 0$. We use the Einstein summation convention everywhere in our calculations. The entropy current density can be written in the form of
\begin{equation}\label{dyn_eos}
    J^i(e,y^k,Y^{kl}) = \frac{q^i}{T} + b^i_j y^j + B^i_{kj} Y^{jk},
\end{equation}

where $b^i_j$ and $B^i_{kj}$ are the Nyíri multipliers \cite{nyiri1991entropy}, constitutive functions that represent the deviation of the entropy current from its local equilibrium form. The entropy current is zero if the heat flux and the internal variables vanish. We remark, without giving the proof here, that in the one-dimensional, linear theory investigated below the form \eqref{dyn_eos} is not an additional assumption: if the entropy density is local, as in \eqref{stat_eos}, and the constitutive functions of an isotropic material depend on the state variables and on their first and second spatial derivatives, then the entropy current \eqref{dyn_eos}, with multipliers that are linear in the internal variables and in the first derivatives, and the linear relations \eqref{soe_1}--\eqref{soe_5} of Section \ref{one-dim-section} are the general solution of the entropy inequality. In the following, \eqref{dyn_eos} is the starting point, and the results of this paper do not depend on this remark.%KC1

The Second Law of thermodynamics is formed by the entropy balance
\begin{gather}\label{sbal}
    \rho \dot s + \partial_i J^i = \Sigma\geq 0
\end{gather}
and the entropy production rate, which can be regrouped in the following way, calculated with \eqref{stat_eos} and \eqref{dyn_eos}:
	\begin{gather}\label{sprod}
		\Sigma = q^i \partial_i \frac{1}{T} - y^i\left(m_{ij} \dot y^j- \partial_j b^j_i\right) + b^i_j \partial_i y^j - Y^{ij}\left(M_{jilk}\dot Y^{kl} - \partial_k B^k_{ji}\right) + B^i_{kj}\partial_i Y^{jk} \geq 0.
	\end{gather}

Along with the Nyíri multipliers $b^i_j$ and $B^i_{kj}$, $f^{i} := \dot y^i$ and $F^{ij} := \dot Y^{ij}$ are also constitutive functions. Then the linear solution of the entropy inequality, using the $\beta:=1/T$ reciprocal temperature notation, becomes
	\begin{gather}\label{Onsgen}
		\begin{pmatrix}
            q^k \\
			m_{lv} f^v- \partial_v b^v_l \\
			b^m_{\;n} \\
			M_{opwz} F^{zw} - \partial_wB^w_{op}\\
			B^q_{rs}
		\end{pmatrix} =
		\begin{pmatrix}
			^{11}L^{ka} & ^{12}L^{k}_{b} & ^{13}L_{d}^{kc} & ^{14}L_{ef}^{k} & ^{15}L_{hi}^{k\;g} \\
			^{21}L^{a}_{l} & ^{22}L_{\;lb} & ^{23}L^{c}_{ld} & ^{24}L_{\;lef} & ^{25}L_{lhi}^{\;g} \\
			^{31}L_{n}^{m\;a} & ^{32}L_{nb}^{m} & ^{33}L_{nd}^{m\;c} & ^{34}L_{nef}^{m} & ^{35}L_{nhi}^{m\;\;g} \\
			^{41}L^{a}_{op} & ^{42}L_{opb} & ^{43}L^{c}_{opd} & ^{44}L_{opef} & ^{45}L_{ophi}^{g} \\
            ^{51}L^{q\;\;a}_{rs} & ^{52}L^{q}_{rsb} & ^{53}L^{q\;\;c}_{rsd} & ^{54}L^{q}_{rsef} & ^{55}L_{rshi}^{q\;g}
		\end{pmatrix}
		\begin{pmatrix}
            \partial_a\beta\\
			-y^b\\
			\partial_cy^d \\
			-Y^{fe}\\
			\partial_gY^{ih}
		\end{pmatrix}.
	\end{gather}
The simplest isotropic symmetry is treated in detail in \cite{fama2021generalized}. The $L$ tensors represent couplings between different physical fluxes and forces. The Second Law requires that the symmetric part of the coefficient matrix in \eqref{Onsgen} is positive semidefinite.

\section{One-dimensional heat transport}\label{one-dim-section}

In one spatial dimension we introduce $q:=q^1$, $y:=y^1$, $Y:=Y^{11}$, $b:=b^1_1$, $B:=B^1_{11}$, and the inductivities reduce to the scalars $m:=m_{11}>0$ and $M:=M_{1111}>0$. We assume a rigid heat conductor at rest; consequently the macroscopic velocity field vanishes ($v=0$) and the material time derivatives reduce to partial time derivatives (i.e. $\dot y = \partial_t y$). The balance of internal energy \eqref{en_bal} becomes
\begin{equation}\label{en_bal1d}
    \rho c_v \partial_t T + \partial_x q = 0.
\end{equation}
The equations \eqref{dyn_eos} and \eqref{sprod} become
\begin{gather}\label{dyn_eos1d}
    J_1 = \frac{q}{T} + b y + B Y,
    \\\label{sprod1d}
    \Sigma_1 = q\ \partial_x\frac{1}{T} - y\left(m \dot y - \partial_x b\right) + b \partial_x y - Y\left(M\dot Y - \partial_xB\right) + B\partial_xY \geq 0.
\end{gather}

The fluxes $q$, $m\dot y-\partial_x b$, $b$, $M\dot Y-\partial_x B$ and $B$ are connected to the thermodynamic forces $\partial_x\beta$, $-y$, $\partial_x y$, $-Y$ and $\partial_x Y$ by the conductivity matrix
	\begin{gather}\label{Onsgen1d}
	\mathbf{L} =
		\begin{pmatrix}
			\ehlaelso     & \ehlamasodik    & 0 			& 0 			& \ehlaharmadik 	\\
			\ehlanegyedik & \ehlaotodik     & 0 			& 0 			& \ehlahatodik 	\\
			0 		    & 0             & \ehkaelso    & \ehkamasodik 	& 0				\\
			0		    & 0             & \ehkaharmadik & \ehkanegyedik    & 0	\\
			\ehlahetedik & \ehlanyolcadik & 0 			& 0 			& \ehlakilencedik
		\end{pmatrix}
		.
	\end{gather}
The zeros are consequences of the tensorial orders in isotropic materials: in three dimensions the couplings of vectors with second-order tensors are prohibited and the couplings of vectors with third-order tensors are allowed, see \cite{fama2021generalized}, which shows the limited validity of the Curie principle. No Onsager or Casimir reciprocity is assumed, the antisymmetric parts of the cross-coefficients are kept. The lower right $4\times4$ block of the conductivity matrix has the same structure as the one of \cite{somogyfoki2025thermodynamics}, and the indices are chosen such that its coefficients $\ehlaotodik$, $\ehlahatodik$, $\ehlanyolcadik$, $\ehlakilencedik$ and $\kappa_{uv}$ correspond to the coefficients with the same indices there; the index $\iA$ refers to the temperature gradient and to the heat flux, which have no counterpart among the state variables there.
\par

\paragraph{Thermodynamic restrictions.} After a permutation of the rows and columns the matrix \eqref{Onsgen1d} is block diagonal, with a $3\times3$ $\lambda$-block (the first, second and fifth rows and columns) and a $2\times2$ $\kappa$-block. We introduce the symmetric and antisymmetric parts of the cross-coefficients of the $\lambda$-block, with the indices $u,v\in\{\iA,\iB,\iC\}$, $u\neq v$, and of the $\kappa$-block,
\begin{equation}\label{sym_antisym}
    \hat\lambda_{uv} = \frac{\lambda_{uv}+\lambda_{vu}}{2}, \quad
    \check\lambda_{uv} = \frac{\lambda_{uv}-\lambda_{vu}}{2}, \quad
    \ks = \frac{\ehkamasodik+\ehkaharmadik}{2}, \quad
    \ka = \frac{\ehkamasodik-\ehkaharmadik}{2}.
\end{equation}
As in \cite{somogyfoki2025thermodynamics,van2026thermodynamic}, the hat denotes the symmetric and the check the antisymmetric part.
Nonnegative entropy production requires the symmetric part of both blocks to be positive (semi)definite. By Sylvester's criterion the strict conditions are
\begin{gather}\label{PD_lambda}
    \ehlaelso,\ \ehlaotodik,\ \ehlakilencedik > 0, \qquad
    \Lambda_{uv} := \lambda_{uu}\lambda_{vv} - \hat\lambda_{uv}^2 > 0 \quad (u<v), \qquad
    \det \Lams > 0,\\ \label{PD_kappa}
    \ehkaelso,\ \ehkanegyedik > 0, \qquad K := \ehkaelso\ehkanegyedik - \ks^2 > 0,
\end{gather}
where $\Lams$ is the symmetric part of the $\lambda$-block. Since $\lambda_{uv}\lambda_{vu} = \hat\lambda_{uv}^2 - \check\lambda_{uv}^2$, the antisymmetric parts contribute positively to the combinations appearing below, e.g.
\begin{equation}\label{example_block}
    \ehlaelso\ehlaotodik - \ehlamasodik\ehlanegyedik = \LamAB + \laAB^2 > 0, \qquad
    \ehlaelso\ehlakilencedik - \ehlaharmadik\ehlahetedik = \LamAC + \laAC^2 > 0 .
\end{equation}
If a diagonal coefficient vanishes, the positive semidefiniteness forces the symmetric parts in the corresponding row and column to vanish, e.g. $\ehlakilencedik=0$ implies $\lsAC=\lsBC=0$, and $\ehkaelso=0$ implies $\ks=0$. In these special cases the antisymmetry of the respective cross-couplings is not an additional assumption, it is a consequence of the semidefiniteness.

With the $\lambda_{uv}$ and $\kappa_{uv}$ coefficients, the linear solution of the entropy inequality becomes
\begin{align}
    q &= \ehlaelso \partial_x \beta - \ehlamasodik y + \ehlaharmadik \partial_x Y, \label{soe_1}\\
    m \dot y -\partial_x b &= \ehlanegyedik \partial_x \beta - \ehlaotodik y + \ehlahatodik \partial_x Y, \\
    b &= \ehkaelso \partial_x y - \ehkamasodik Y, \\
    M \dot Y - \partial_x B &= \ehkaharmadik \partial_x y - \ehkanegyedik Y,\\
    B &= \ehlahetedik \partial_x \beta - \ehlanyolcadik y + \ehlakilencedik \partial_x Y \label{soe_5}.
\end{align}

\subsection{Transport and rate forms}\label{sec:rateform}

By eliminating the Nyíri multipliers $b$ and $B$ from \eqref{soe_1}--\eqref{soe_5}, one obtains the so-called \textit{transport form} of the equations, namely, the constitutive equation of $q$ and the evolution equations of $y$ and $Y$, which look like
\begin{align}
    q - \ehlaelso \partial_x \beta &= - \ehlamasodik y + \ehlaharmadik \partial_x Y, \label{1d_transport_form}\\
    \ehlanegyedik \partial_x \beta &= m \partial_t {y} + \ehlaotodik y - \ehkaelso \partial_{xx} y + (\ehkamasodik - \ehlahatodik) \partial_x Y, \label{transport_y}\\
    \ehlahetedik \partial_{xx} \beta &= (\ehlanyolcadik - \ehkaharmadik) \partial_x y + M \partial_t {Y} + \ehkanegyedik Y - \ehlakilencedik \partial_{xx} Y. \label{transport_Y}
\end{align}

By eliminating also the internal variables $y$ and $Y$ (for detailed calculations, see Appendix \ref{appendix_rateform}), one may obtain the so-called \textit{rate form} equation of the heat flux:
\begin{equation}\label{simple_rate_eq}
    \mathcal{D}q = \mathcal{N}\partial_x\beta,
\end{equation}
where $\mathcal{D}$ and $\mathcal{N}$ are differential operators with constant coefficients, of second order in time and fourth order in space. They are given explicitly in eq.~\eqref{1d_rate_form} of Appendix \ref{appendix_rateform}. With the linearized balance of internal energy, $\rho c_vT_0^2\,\partial_t\beta=\partial_xq$, which follows from \eqref{en_bal1d} with $\delta T\approx-T_0^2\,\delta\beta$ around a homogeneous equilibrium at the temperature $T_0$, the heat flux can be eliminated: applying $\partial_x$ to \eqref{simple_rate_eq} and using that the operators commute, one obtains the single equation of the reciprocal temperature,
\begin{equation}\label{temperature_eq}
    \rho c_vT_0^2\,\partial_t\mathcal{D}\beta = \partial_{xx}\mathcal{N}\beta .
\end{equation}
We call \eqref{simple_rate_eq} the heat flux equation and \eqref{temperature_eq} the temperature equation. The degeneracy of the special cases is counted on both levels (Section \ref{sec:hierarchy} and Appendix \ref{appendix_counts}).

\subsection{Physical coefficients}\label{sec:physcoeff}

For a more transparent physical picture, we divide \eqref{1d_rate_form} by $\ehkanegyedik\ehlaotodik>0$ and introduce physical coefficients, which are collected in Table \ref{tab:terms} with their physical meanings listed. The rate equation then takes the form
\begin{equation}\label{final_rate_eq_with_coeffs}
\begin{aligned}
&\Big[1 + \tau_y \tau_Y \partial_{tt} + (\tau_y + \tau_Y) \partial_t - (\tau_y \ell_Y^2 + \tau_Y \ell_y^2) \partial_{t}\partial_{xx} - (\ell_y^2+\ell_Y^2 + a_ya_Y) \partial_{xx} + \ell_y^2 \ell_Y^2 \partial_{xxxx}\Big] q =\\
&\lth\Big[1 + \tym\tau_Y \partial_{tt} + (\tau_Y + \tym) \partial_t - (\tau_y\lYm +\tau_Y\lym) \partial_{t}\partial_{xx} + \frac{\Khc}{\lth}\partial_{xx} + \ell_y^2\lYm \partial_{xxxx} \Big] \partial_x \beta,
\end{aligned}
\end{equation}
where we used the following notation:
\begin{align*}
\text{Relaxation times: } \quad & \tau_y = \frac{m}{\ehlaotodik}, \quad \tau_Y = \frac{M}{\ehkanegyedik}, \quad \tym=\frac{\ehlaelso}{\lth}\,\tau_y, \\
\text{Fourier conductivity: } \quad & \lth = \ehlaelso - \frac{\ehlamasodik \ehlanegyedik}{\ehlaotodik} = \frac{\LamAB+\laAB^2}{\ehlaotodik} > 0, \\
\text{Square lengths: } \quad & \ell_y^2 = \frac{\ehkaelso}{\ehlaotodik}, \quad \ell_Y^2 = \frac{\ehlakilencedik}{\ehkanegyedik}, \\ & \lym=\frac{\ehlaelso}{\lth}\,\ell_y^2, \quad \lYm=\frac{\ehlaelso\ehlakilencedik-\ehlaharmadik\ehlahetedik}{\lth\,\ehkanegyedik}, \\
\text{Coupling strengths: } \quad & a_y = \frac{\ehlanyolcadik - \ehkaharmadik}{\ehkanegyedik}, \quad a_Y = \frac{\ehkamasodik - \ehlahatodik}{\ehlaotodik}, \\
\text{Modified hyperconductivity: } \quad & \Khc = -\frac{\Xi}{\ehlaotodik\ehkanegyedik} = -\ehlaelso a_ya_Y - \lth\left(\lym + \ell_Y^2\right) \\ & \qquad + \frac{\ehlaharmadik\ehlahetedik}{\ehkanegyedik} - \frac{\ehlaharmadik\ehlanegyedik}{\ehlaotodik}\,a_y + \frac{\ehlamasodik\ehlahetedik}{\ehkanegyedik}\,a_Y .
\end{align*}

The left hand side of equation \eqref{final_rate_eq_with_coeffs} represents the dynamic response of the heat flux $q$, while the right hand side represents the thermodynamic driving forces sourcing the flux.

\begin{table}[H]
\centering
\begin{tabular}{lll}
\hline
operator & left hand side ($q$) & right hand side ($\partial_x\beta$) \\
\hline
$1$ & -- & Fourier ($\lth$) \\
$\partial_{tt}$ & inertia ($\tau_y\tau_Y$) & force inertia ($\tym\tau_Y$) \\
$\partial_t$ & relaxation ($\tau_y+\tau_Y$) & force relaxation ($\tau_Y+\tym$) \\
$\partial_t\partial_{xx}$ & non-local lag & non-local force lag \\
$\partial_{xx}$ & diffusion ($\ell_y^2+\ell_Y^2+a_ya_Y$) & non-local drive ($\Khc$) \\
$\partial_{xxxx}$ & ballisticity ($\ell_y^2\ell_Y^2$) & ballisticity ($\ell_y^2\lYm$) \\
\hline
\end{tabular}
\caption{Physical interpretation of the terms of the rate equation \eqref{final_rate_eq_with_coeffs}.}
\label{tab:terms}
\end{table}
With this normalization $\tym$ is a time, $\lym$, $\lYm$ and $\Khc/\lth$ are (signed) squared lengths, and $\lth$ is the only coefficient with the dimension of a conductivity. The Fourier heat conduction coefficient is $\lambda_F = \lth/T^2$, as the thermodynamic force is the gradient of the reciprocal temperature. The coupling strengths are labelled as in eqs.~(29)--(30) of \cite{somogyfoki2025thermodynamics}. Then the evolution equations are:
\begin{align}
    \tau_y\dot y + y - \ell_y^2\partial_{xx}y + a_Y\partial_x Y &= \frac{\ehlanegyedik}{\ehlaotodik}\partial_x\beta, \label{y_phys}\\
   \tau_Y\dot Y + Y - \ell_Y^2\partial_{xx}Y + a_y\partial_x y &= \frac{\ehlahetedik}{\ehkanegyedik}\partial_{xx}\beta. \label{Y_phys}
\end{align}
The left hand side operator of the rate equation \eqref{final_rate_eq_with_coeffs} has the hierarchical form
\begin{equation}\label{hierarchical}
    \mathcal{D}/(\ehkanegyedik\ehlaotodik) = \big(1+\tau_Y\partial_t-\ell_Y^2\partial_{xx}\big)\big(1+\tau_y\partial_t-\ell_y^2\partial_{xx}\big) - a_ya_Y\,\partial_{xx},
\end{equation}
analogous to eq.~(32) of \cite{somogyfoki2025thermodynamics}, and the rate equation (26) of \cite{VanEta15a} has the same structure, in expanded form.

The Second Law bounds the coupling product $a_ya_Y$ from below (Appendix \ref{appendix_aybound}):
\begin{equation}\label{ayaY_bound}
    a_ya_Y > -\left(\ell_y+\ell_Y\right)^2, \qquad\text{i.e.}\qquad \ell_y^2+\ell_Y^2+a_ya_Y > -2\ell_y\ell_Y ,
\end{equation}
and the bound is sharp. The diffusion coefficient of the left hand side of \eqref{final_rate_eq_with_coeffs} may thus be negative. Therefore the inequality $l_q^2+l_Q^2+a_qa_Q\ge0$, eq.~(50) of \cite{somogyfoki2025thermodynamics}, which expresses the nonnegativity of the corresponding coefficient there, is not a consequence of the Second Law; it is not necessary for stability either \cite{van2026thermodynamic}.

\subsection{Parallel channel structure}\label{sec:channels}

The relation of the present theory to the $(q,Q)$ theory of \cite{somogyfoki2025thermodynamics} becomes transparent if the tensorial internal variable does not enter the heat flux directly and is not driven directly by the temperature gradient, $\ehlaharmadik=\ehlahetedik=0$. Let us introduce the rescaled internal variables and the conductivity of the internal variable channel
\begin{equation}\label{channel_def}
    q_y := -\ehlamasodik\,y, \qquad Q := -\ehlamasodik\,Y, \qquad \ly := \lth - \ehlaelso = -\frac{\ehlamasodik\ehlanegyedik}{\ehlaotodik} .
\end{equation}
It is important to note that for $\ehlamasodik=0$ the internal variables do not enter the heat flux, and $q=\ehlaelso\partial_x\beta$ is the Fourier law, whatever the evolution of $y$ and $Y$ should be. From now on, all calculations assume $\ehlamasodik\neq0$ unless stated otherwise.

\begin{proposition}\label{prop:channels}
Let $\ehlaharmadik=\ehlahetedik=0$ hold. Then the heat flux is the sum of a direct Fourier channel and of an internal variable channel,
\begin{equation}\label{channels}
    q = \ehlaelso\,\partial_x\beta + q_y ,
\end{equation}
where $(q_y,Q)$ satisfy the equations of the $(q,Q)$ theory of \cite{somogyfoki2025thermodynamics}, eqs.~(29)--(30) there, with $\lth$ replaced by $\ly$ and with the identification $\tau_q\leftrightarrow\tau_y$, $l_q\leftrightarrow\ell_y$, $\tau_Q\leftrightarrow\tau_Y$, $l_Q\leftrightarrow\ell_Y$, $a_qa_Q\leftrightarrow a_ya_Y$:
\begin{align}
    \tau_y\dot q_y + q_y - \ell_y^2\partial_{xx}q_y + a_Y\partial_x Q &= \ly\,\partial_x\beta, \label{qy_eq}\\
    \tau_Y\dot Q + Q - \ell_Y^2\partial_{xx}Q + a_y\partial_x q_y &= 0. \label{Q_eq}
\end{align}
Consequently the rate form \eqref{final_rate_eq_with_coeffs} is
\begin{equation}\label{channel_rate}
\begin{aligned}
    \mathcal{D}\big(q - \ehlaelso\partial_x\beta\big) &= \ly\big(1+\tau_Y\partial_t-\ell_Y^2\partial_{xx}\big)\partial_x\beta,
    \qquad~~\text{i.e.}\\
    \mathcal{N} &= \ehlaelso\mathcal{D} + \ly\big(1+\tau_Y\partial_t-\ell_Y^2\partial_{xx}\big),
\end{aligned}
\end{equation}
with $\mathcal{D}$ normalized as in \eqref{hierarchical}.
\end{proposition}
The proof is a direct substitution, see Appendix \ref{appendix_channels}. The thermodynamic conditions \eqref{PD_lambda} require $\ehlaelso>0$ and $\lth=\ehlaelso+\ly>0$, but not the positivity of $\ly$, as the sign of the channel conductivity is the sign of $-\ehlamasodik\ehlanegyedik = \laAB^2-\lsAB^2$. In the $(q,Q)$ theory $\ehlaelso=0$, hence $\ly=\lth>0$ there. The physical coefficients of \eqref{final_rate_eq_with_coeffs} are then expressed by the ratio $r:=\ehlaelso/\lth$,
\begin{equation}\label{r_def}
    \tym = r\,\tau_y, \qquad \lym = r\,\ell_y^2, \qquad \lYm = r\,\ell_Y^2, \qquad \Khc = -\lth\,\ell_Y^2 - \ehlaelso\left(\ell_y^2+a_ya_Y\right).
\end{equation}
Proposition \ref{prop:channels} has three consequences. First, the family $\ehlaharmadik=\ehlahetedik=0$ has exactly one parameter more than the $(q,Q)$ theory: the splitting of the Fourier conductivity $\lth$ into the direct part $\ehlaelso$ and the channel part $\ly$. Second, every degeneracy of the $(q,Q)$ theory, i.e. every factorization of the operator $\mathcal{D}$, is inherited by the internal variable channel; the Fourier channel can resolve a degeneracy only through the additional term $\ehlaelso\partial_x\beta$. Third, the coefficients $\ehlaharmadik$ and $\ehlahetedik$ are the only sources of structures that are absent from the $(q,Q)$ theory; they couple the tensorial variable to the heat flux and to the temperature gradient through spatial derivatives, therefore they modify the spatial and not the temporal structure of the rate equation.

\paragraph{Reciprocity relations.} No reciprocity relation is assumed, but the symmetric and the antisymmetric parts of the cross-couplings play different roles in the rate equation. First, the conductivity of the internal variable channel is $\ly=(\laAB^2-\lsAB^2)/\ehlaotodik$: Onsager reciprocity of the coupling of the heat flux and the vectorial variable, $\laAB=0$, gives $\ly\le0$, and Casimir reciprocity, $\lsAB=0$, gives $\ly\ge0$. This sign determines the ratio of the Jeffreys time constants (Section \ref{sec:jeffreys}). Second, the product of the coupling strengths is $a_ya_Y=(v^2-w^2)/(\ehlaotodik\ehkanegyedik)$, where $w$ and $v$ are the symmetric and the antisymmetric parts of the $y$--$Y$ cross-couplings (Appendix \ref{appendix_aybound}). Onsager reciprocity of these couplings, $v=0$, gives $a_ya_Y\le0$, Casimir reciprocity, $w=0$, gives $a_ya_Y\ge0$, and a negative diffusion coefficient of the heat flux requires $w^2>v^2$, the dominance of the symmetric part. Third, if a diagonal coefficient vanishes, as in the local limit (Section \ref{sec:ET}) and in the family $\ehlaotodik=0$ (Section \ref{sec:GN}), the semidefiniteness of the conductivity matrix enforces antisymmetric, Casimir-type cross-couplings, without any assumption on the time reversal parity of the internal variables.

\section{Special cases}\label{sec:special}

The full normalized rate equation for the heat flux $q$ is given by equation \eqref{final_rate_eq_with_coeffs}. One cannot eliminate a term from the rate equation arbitrarily; physically relevant special cases emerge only when specific thermodynamic coefficients are restricted \cite{somogyfoki2025thermodynamics}. The special cases are therefore given by conditions on the original coefficients $\lambda_{uv}$, $\kappa_{uv}$, and then interpreted with the physical parameters.
Two kinds of relations connect the equations of the family:
\begin{itemize}
    \item A \emph{restriction} sets coefficients (or combinations of the coefficients) of the conductivity matrix to zero in the same state space. The restricted equation is an exact special case.
    \item A \emph{reduction} removes an internal variable from the state space. As a limit, $\tau_y\to0$ or $\tau_Y\to0$, it would require $m=0$ or $M=0$, where the entropy does not depend on the variable anymore. Therefore, a reduction is not a special case of the larger model but its approximation for processes that are slow compared to the relaxation time, in which the internal variable is slaved to the other fields.
\end{itemize}

These notions qualify the relation of two models and not the models themselves: the reduced model is a thermodynamic theory in its own, smaller state space. For example, the Fourier law is the linear solution of the entropy inequality if the state space is spanned by the internal energy alone; it is a restriction of the present family, when the internal variables are decoupled from the heat flux; and it is a reduction of the Maxwell--Cattaneo--Vernotte equation. Which state space is necessary for a given material and process is a modelling choice, to be decided by experiments. Note that $\ehlaotodik>0$, $\ehkanegyedik>0$ and $\lth>0$ follow from \eqref{PD_lambda}--\eqref{PD_kappa} and \eqref{example_block}, hence the physical coefficients are always well defined; the only exception is the boundary case $\ehlaotodik=0$ of Section \ref{sec:GN}, which is treated with the original coefficients.

\subsection{Decoupled internal variables: $a_y = 0$ and $a_Y = 0$}
The general system of constitutive partial differential equations becomes decoupled if the cross-couplings between the internal variables vanish. According to our definitions, this occurs when $\ehkamasodik = \ehlahatodik$ ($a_Y=0$) and $\ehkaharmadik = \ehlanyolcadik$ ($a_y=0$). If both conditions are fulfilled, the evolution equations of $y$ and $Y$ will be independent of each other, both internal variables acting as parallel source terms for the heat flux $q$:
\begin{equation}
\begin{aligned}
    \tau_y \dot{y} + y - \ell_y^2 \partial_{xx} y &= \frac{\ehlanegyedik}{\ehlaotodik} \partial_x \beta, \\
    \tau_Y \dot{Y} + Y - \ell_Y^2 \partial_{xx} Y &= \frac{\ehlahetedik}{\ehkanegyedik} \partial_{xx} \beta, \\
    q &= \ehlaelso \partial_x \beta - \ehlamasodik y + \ehlaharmadik \partial_x Y.
\end{aligned}
\end{equation}

\subsubsection{Fourier, Maxwell--Cattaneo--Vernotte, Guyer--Krumhansl\protect\\ and Guyer--Krumhansl--Jeffreys equations}\label{sec:GKJ}

The simplest classical heat conduction theories are obtained when the tensorial internal variable $Y$ does not influence the heat flux and $\ehlaharmadik=\ehlahetedik=0$ and $a_Y=0$ hold. Then the operator $(1+\tau_Y\partial_t-\ell_Y^2\partial_{xx})$ is a common factor of both sides of \eqref{final_rate_eq_with_coeffs} and can be removed, and the rate equation becomes the \emph{Guyer--Krumhansl--Jeffreys equation}, which contains both the nonlocal term of the Guyer--Krumhansl equation and the retardation term of the Jeffreys equation, as follows:
\begin{equation}\label{GK_Jeffreys}
    \tau_y \dot{q} + q - \ell_y^2 \partial_{xx} q = \lth\left(1 + \tym\partial_t - \lym\partial_{xx}\right) \partial_x \beta .
\end{equation}

By Proposition \ref{prop:channels} this is $(1+\tau_y\partial_t-\ell_y^2\partial_{xx})(q-\ehlaelso\partial_x\beta) = \ly\partial_x\beta$: a Fourier channel in parallel with a Guyer--Krumhansl channel. Consequently the retardation time and the retardation length are locked to each other,
\begin{equation}\label{GKJ_lock}
    \frac{\tym}{\tau_y} = \frac{\lym}{\ell_y^2} = r = \frac{\ehlaelso}{\lth},
\end{equation}
and \eqref{GK_Jeffreys} has four independent parameters, $\lth$, $r$, $\tau_y$ and $\ell_y^2$, for its five coefficients. The reason is that the Fourier channel has neither memory nor nonlocality, therefore it retards the relaxation and the nonlocal terms with the same factor.

In this sense the Guyer--Krumhansl--Jeffreys equation is degenerate on the level of the heat flux equation, with one relation among its coefficients. However, the degeneracy is not present on the level of the temperature equation. In the linear approximation the balance of internal energy is $\rho c_vT_0^2\,\partial_t\beta=\partial_xq$, therefore the nonlocal term of the left hand side of \eqref{GK_Jeffreys} is equivalent to a retardation term, $\ell_y^2\partial_{xx}q=\rho c_vT_0^2\ell_y^2\,\partial_t\partial_x\beta$, and \eqref{GK_Jeffreys} becomes
\begin{equation}\label{GKJ_temperature}
    \tau_y\dot q + q = \lth\left(1+\tau_T\partial_t-\lym\partial_{xx}\right)\partial_x\beta, \qquad \tau_T := \tym + \frac{\rho c_vT_0^2}{\lth}\,\ell_y^2 ,
\end{equation}
a Jeffreys equation with a third-order spatial derivative, whose four coefficients $\tau_y$, $\lth$, $\tau_T$ and $\lym$ are, in general, independent functions of the four parameters. The temperature history in the bulk does not distinguish the Guyer--Krumhansl term from the retardation of the Jeffreys equation, thus, in one spatial dimension, the two forms are equivalent on the solutions of the energy balance \cite{both2016deviation}. In particular, the temperature equations of the Guyer--Krumhansl and of the Jeffreys equations are of the same form. However, in three dimensions only the temperature equations of the isotropic Guyer--Krumhansl and Jeffreys equations have the same form, because the energy balance contains only the divergence of the heat flux. The heat flux equations are not equivalent there, since they differ in the solenoidal part of the heat flux, which obeys a separate equation and influences the temperature only through the boundary conditions \cite{szucs2024investigating}.

The classical Fourier heat conduction law emerges if also the vectorial internal variable is decoupled from the heat flux, $\ehlamasodik=\ehlanegyedik=0$. Then $\lth=\ehlaelso$ and
\begin{equation}
    q = \lth \partial_x \beta .
\end{equation}
This means that although the internal variables are not observable in the heat flux, they still evolve.

The Guyer--Krumhansl (GK) and Maxwell--Cattaneo--Vernotte (MCV) equations require the vanishing of the force terms $\tym$ and $\lym$, that is $\ehlaelso=0$: the heat is conducted exclusively through the internal variable. Then positive semidefiniteness requires $\lsAB=0$, i.e. $\ehlanegyedik=-\ehlamasodik$, and $\lth=\ly=\ehlamasodik^2/\ehlaotodik>0$. In this case $q=-\ehlamasodik y$, the heat flux is proportional to the internal variable, and we obtain the GK equation
\begin{equation}
    \tau_y \dot{q} + q - \ell_y^2 \partial_{xx} q = \lth \partial_x \beta,
\end{equation}
and, if additionally $\ehkaelso=0$ ($\ell_y=0$), the MCV equation
\begin{equation}
    \tau_y \dot{q} + q = \lth \partial_x \beta .
\end{equation}

The Fourier, MCV and GK equations are obtained with the same number of independent coefficients as in \cite{somogyfoki2025thermodynamics}. There, the Fourier law is obtained with $\tau_q=0$, i.e. as a reduction. One new element of this family is the Guyer--Krumhansl--Jeffreys equation \eqref{GK_Jeffreys}. Unlike the degenerate forms observed in the Jeffreys case when the heat flux itself is strictly treated as a state variable, these classical equations emerge naturally and nondegenerately from the abstract internal variable framework.

\subsection{Local limit and Extended Thermodynamics: $\ell_y = 0$ and $\ell_Y = 0$}\label{sec:ET}
If the second spatial derivatives in the original transport equations are zero ($\ehkaelso = 0$ and $\ehlakilencedik = 0$), the system becomes analogous to the one-dimensional versions of Rational Extended Thermodynamics\footnote{In the $(q,Q)$ theory, $\ehlaelso=\ehlaharmadik=\ehlahetedik=0$, it is the Extended Thermodynamics case of Section 4.2 of \cite{somogyfoki2025thermodynamics}, and we keep this name for the member $\ehlaelso=\ehlaharmadik=\ehlahetedik=0$ of the local limit, which is symmetric hyperbolic with relaxation. If $\ehlaelso>0$, the direct Fourier channel makes the local limit hyperbolic--parabolic, and if $\ehlaharmadik\neq0$, the tensorial variable adds a conservative coupling of second order.}. We will call this case the \textit{local limit}. Despite its name, it is a restriction by the definition in Section \ref{sec:special}: the diffusion coefficients are set to zero in the same state space. In this limit, the spatial diffusion of the variables is absent \cite{somogyfoki2025thermodynamics, muller1998rational}. The positive semidefiniteness of the conductivity matrix then requires $\ks=0$, $\lsAC=0$ and $\lsBC=0$, that is $\ehkaharmadik=-\ehkamasodik$, $\ehlahetedik=-\ehlaharmadik$ and $\ehlanyolcadik=-\ehlahatodik$. Consequently,
\begin{equation}\label{ET_a}
\begin{aligned}
    a_ya_Y &= \frac{(\ehkamasodik-\ehlahatodik)^2}{\ehlaotodik\ehkanegyedik} =: a^2 \ge 0, \qquad \lYm = \frac{\ehlaharmadik^2}{\lth\,\ehkanegyedik}, \\
    \Khc &= -\ehlaelso a^2 - \lth\,\lYm - \frac{\ehlamasodik\ehlaharmadik}{\ehkanegyedik}a_Y - \frac{\ehlaharmadik\ehlanegyedik}{\ehlaotodik}a_y,
\end{aligned}
\end{equation}
and the rate equation contains the term $-a^2\partial_{xx}q$, as in eq.~(63) of \cite{somogyfoki2025thermodynamics}. In this special case, the antisymmetry of the cross-couplings is not an additional assumption, it follows from the vanishing of the diagonal coefficients and from the semidefiniteness of the conductivity matrix.

By Proposition \ref{prop:channels}, a member of the local limit is the Extended Thermodynamics system of \cite{somogyfoki2025thermodynamics}, eqs.~(60)--(61) there, where $\ehlaelso=\ehlaharmadik=\ehlahetedik=0$. This is called the ballistic-conductive case in \cite{kovacs2015generalized} and we are also going to use this name for it. Its rate equation,
\begin{equation}\label{ballistic_conductive_eq}
    \tau_y\tau_Y\ddot q+(\tau_y+\tau_Y)\dot q+q-a^2\partial_{xx}q =\lth\left(1+\tau_Y\partial_t\right)\partial_x\beta,
\end{equation}
is eq.~(63) in \cite{somogyfoki2025thermodynamics}. The degeneracy noted there is inherited: the five coefficients of the heat flux equation are functions of four parameters, $\tau_y$, $\tau_Y$, $a^2$ and $\lth$. On the level of the temperature equation, the term $-a^2\partial_{xx}q=-a^2\rho c_vT_0^2\,\partial_t\partial_x\beta$ is a retardation term, and the four coefficients are all independent (Table \ref{tab:cases}). More explicitly, on the solutions of the energy balance, eq.~\eqref{ballistic_conductive_eq} becomes
\begin{equation}\label{burgers_T}
    (1+\tau_y\partial_t)(1+\tau_Y\partial_t)\,q = \lth\left(1+\tau_B\partial_t\right)\partial_x\beta, \qquad \tau_B := \tau_Y + \frac{\rho c_vT_0^2}{\lth}\,a^2 ,
\end{equation}
a Burgers type equation, in general without a common factor, whose four coefficients, $\tau_y\tau_Y$, $\tau_y+\tau_Y$, $\lth$ and $\lth\tau_B$, are independent.

\subsubsection{Jeffreys equation (first-order dual-phase-lag)}\label{sec:jeffreys}

If, in addition, the tensorial variable is decoupled from $q$ and $y$ ($\ehlaharmadik=\ehlahetedik=0$ and $\ehkamasodik=\ehlahatodik$, hence $a=0$), but the temporal cross-coupling $\tym$ is maintained ($\ehlaelso\neq0$), equation \eqref{GK_Jeffreys} with $\ell_y=0$ gives the Jeffreys equation:
\begin{equation}\label{jeffreys_eq}
    \tau_y \dot{q} + q = \lth\left(1 + \tym \partial_t\right) \partial_x \beta .
\end{equation}
In previous studies where $q$ and $Q$ were the state variables, the Jeffreys equation was degenerate, possessing only two independent parameters for three coefficients \cite{somogyfoki2025thermodynamics,kovacs2015generalized}. There it was obtained with $\tau_q=0$, i.e. as a reduction, and its hierarchical form, eq.~(72) of \cite{somogyfoki2025thermodynamics},
\begin{equation}
    (\tau_Q\partial_t+1)(q-\lth\partial_x\beta)=0,
\end{equation}
shows that it is a Fourier law for the heat flux. In the Extended Thermodynamics member, $\ehlaelso=0$, the retardation time vanishes and the Jeffreys equation simply becomes the Maxwell--Cattaneo--Vernotte equation: a Jeffreys equation with independent coefficients requires the direct Fourier channel, therefore it is not obtained in Extended Thermodynamics. Here, in the general internal variable framework, the relaxation time $\tau_y$, the retardation time $\tym$ and the conductivity $\lth$ are all independent: they are determined by $m$, $\ehlaotodik$, $\ehlaelso$ and $\ehlamasodik\ehlanegyedik$, and therefore the degeneracy is resolved. The Jeffreys type heat conduction with independent relaxation and retardation times was introduced by analogy with viscoelastic fluids \cite{joseph1989heat}, and it is the first-order Taylor expansion of the dual-phase-lag model. In these derivations, the thermodynamic background is hidden, and therefore the origin of the stability conditions and of the boundary conditions remains unclear. These questions can be addressed when the equation is obtained from the entropy inequality with a single vectorial internal variable \cite{van2012universality,kovacs2018thermodynamical,ciancio2019derivation}.

Interestingly, the ratio of the two time constants $\tym$ and $\tau_y$
\begin{equation}\label{jeffreys_ratio}
    \frac{\tym}{\tau_y} =: r := \frac{\ehlaelso}{\ehlaelso+\ly} = \frac{\ehlaelso}{\lth} = \frac{\ehlaelso\ehlaotodik}{\ehlaelso\ehlaotodik-\lsAB^2+\laAB^2}.
\end{equation}
has a transparent meaning in the channel structure of Proposition \ref{prop:channels}, that is,
\begin{align}
    q &= \ehlaelso\partial_x\beta + q_y, \quad\text{with}\\
    \ly\partial_x\beta &= (1+\tau_y\partial_t)q_y.
\end{align}
The ratio in eq. \eqref{jeffreys_ratio} is larger than one if $\lsAB^2>\laAB^2$, when the symmetric part of the cross-coupling of the heat flux and the internal variable dominates and the channel conductivity $\ly$ is negative, and smaller than one otherwise. In particular, Onsager reciprocity ($\laAB=0$) gives $\tym\ge\tau_y$, the so-called over-diffusive regime, while Casimir reciprocity ($\lsAB=0$) gives $\tym\le\tau_y$. Both regimes are compatible with the Second Law, which requires only $\ehlaelso>0$ and $\lth=\ehlaelso+\ly>0$. The second regime appears in the literature as a consequence of a particular microstructure: the mixture interpretation of Giorgi, Morro and Zullo \cite{giorgi2024modeling}, a Fourier and a Maxwell--Cattaneo--Vernotte component with positive conductivities in parallel, gives $\tym<\tau_y$; in our notation this is $\ly>0$. The effective equation of two-phase heterogeneous materials derived in \cite{kovacs2026origin} by volume averaging is inherently over-diffusive; there, however, the retardation belongs to the temperature equation and does not originate from the ratio \eqref{jeffreys_ratio}, see Section \ref{sec:Khc}. In both regimes, the fundamental solutions of the Jeffreys type equation violate the maximum principle \cite{rukolaine2013local,rukolaine2014unphysical}.

\subsubsection{Two relaxation times: factorized Burgers type structure}\label{sec:tworelax}

If both internal variables are active ($m,M>0$) in the local limit with $a=0$, the left hand side of \eqref{final_rate_eq_with_coeffs} has no spatial derivatives, and the rate equation becomes
\begin{equation}\label{quintanilla_eq}
    \tau_y \tau_Y \ddot{q} + (\tau_y + \tau_Y) \dot{q} + q = \lth\Big[ 1 + (\tau_Y + \tym) \partial_t + \tym\tau_Y \partial_{tt} - \lYm\left(1+\tau_y\partial_t\right)\partial_{xx} \Big] \partial_x \beta .
\end{equation}

The temporal part of this equation has five coefficients and four parameters, $\tau_y$, $\tau_Y$, $\tym$ and $\lth$. It factorizes as
\begin{equation}\label{factorized_burgers}
    (1+\tau_Y\partial_t)(1+\tau_y\partial_t)q = \lth(1+\tau_Y\partial_t)(1+\tym\partial_t)\partial_x\beta.
\end{equation}

In the terminology of \cite{giorgi2024modeling}, eq. \eqref{quintanilla_eq} is a linear second-order equation whose coefficients satisfy a factorization constraint. It is the counterpart of the degenerate Burgers equation (66), with the hierarchical form (68) of \cite{somogyfoki2025thermodynamics}. The factor $(1+\tau_Y\partial_t)$ is common, and if $\ehlaharmadik=0$ it cancels from both sides, and then eq. \eqref{quintanilla_eq} will become the Jeffreys equation \eqref{jeffreys_eq}. The general Burgers equation eq.~(67) of \cite{somogyfoki2025thermodynamics}, with four independent coefficients, is therefore not obtained as a heat flux equation in the present framework either. On the level of the temperature equation, it is obtained from the ballistic-conductive member, eq.~\eqref{burgers_T}. The coupling of $Y$ to the heat flux is mediated only by $\ehlaharmadik$, which generates the nonlocal forcing $\lYm=\ehlaharmadik^2/(\lth\ehkanegyedik)$ and not a temporal term; a second temporal channel would require a second vectorial internal variable, in agreement with the mixture interpretation of \cite{giorgi2024modeling}.

\subsubsection{Comparison with the linear second-order model of Giorgi, Morro and Zullo \cite{giorgi2024modeling}}\label{GMZ}
It is instructive to compare eq.~\eqref{quintanilla_eq} with the stability condition of the linear second-order model of \cite{giorgi2024modeling}, eq.~(41) there. That condition is derived from the Routh--Hurwitz conditions of the characteristic equation of the corresponding temperature equation and it is required for all eigenvalues of the Laplacian, i.e. it expresses the positivity of the Hurwitz determinant of the cubic characteristic polynomial for every wave number. It is not a consequence of thermodynamic consistency there\footnote{In their notation the rate equation is $\lambda\ddot{q}+\tau\dot{q}+q=-\mu\nabla\theta-\tau\nu\nabla\dot\theta-\lambda\kappa\nabla\ddot\theta$, eq.~(25) there, and the condition is $\mu < (\sqrt{\lambda\kappa}+\sqrt{\tau^2\nu})^2/\lambda$. Here we identify $\lambda = \tau_y\tau_Y$, $\tau = \tau_y+\tau_Y$, $\mu\propto\lth$, $\tau\nu\propto\lth(\tau_Y+\tym)$ and $\lambda\kappa\propto\lth\tym\tau_Y$ with the same factor of proportionality, $1/T_0^2$, which follows from $\partial_x\beta\approx-\partial_xT/T_0^2$. The condition is invariant under a common rescaling of $\mu$, $\nu$ and $\kappa$, therefore the factor drops out, and the comparison concerns the temporal part of eq.~\eqref{quintanilla_eq}.}. This condition reads
\begin{equation}\label{burgers_tau_ineq}
    \tau_y\tau_Y < \big(\sqrt{\tym\tau_Y}+\sqrt{(\tau_Y+\tym)(\tau_y+\tau_Y)}\big)^2,
\end{equation}
which is satisfied identically, because the right hand side is greater than or equal to $(\tau_Y+\tym)(\tau_y+\tau_Y)>\tau_y\tau_Y$. Hence the stability condition of the linear second-order model, which is not a consequence of thermodynamic consistency in \cite{giorgi2024modeling}, is automatic in the present framework, because the concavity of the entropy is a postulate, $m,M>0$, while in \cite{giorgi2024modeling} the free energy is not required to be convex and the sign of the relaxation times is not fixed by thermodynamics.

\subsection{Vanishing relaxation of the vectorial variable ($\ehlaotodik=0$)}\label{sec:GN}

The relaxation coefficient $\ehlaotodik$ of the vectorial internal variable may vanish and then the symmetric part of the conductivity matrix will only be semidefinite. In this case, the Second Law requires $\lsAB=\lsBC=0$ (that is $\ehlanegyedik=-\ehlamasodik$ and $\ehlanyolcadik=-\ehlahatodik$). This is the counterpart of the family $\ehlaotodik=0$ of \cite{somogyfoki2025thermodynamics}, Section 4.3 there, called heat conduction without Fourier. The physical coefficients $\tau_y$ and $\lth$ are not defined, and the transport form of the equations with $\ehlaharmadik=\ehlahetedik=0$ is
\begin{align}
    q &= \ehlaelso\partial_x\beta + q_y, \qquad\qquad \dot q_y - \xi_y\partial_{xx}q_y - \frac{\ehlamasodik(\ehkamasodik-\ehlahatodik)}{m}\,\partial_x Y = \kappa_e\,\partial_x\beta, \label{GN_qy}\\
    &\tau_Y\dot Y + Y - \ell_Y^2\partial_{xx}Y - \frac{a_y}{\ehlamasodik}\partial_x q_y = 0, \qquad \xi_y := \frac{\ehkaelso}{m}, \quad \kappa_e := \frac{\ehlamasodik^2}{m}, \label{GN_Y}
\end{align}
where $q_y=-\ehlamasodik y$ as before. The internal variable channel is the family (73)--(74) of \cite{somogyfoki2025thermodynamics}, with $\kappa_e$ in the role of $\kappa$ there. In the local limit with $\ehkamasodik=\ehlahatodik$ the tensorial variable decouples and
\begin{equation}\label{GN_III}
    \dot q = \kappa_e\,\partial_x\beta + \ehlaelso\,\partial_x\dot\beta ,
    \qquad\text{i.e.}\qquad
    q = \kappa_e\,\partial_x\chi + \ehlaelso\,\partial_x\beta, \quad \dot{\chi} = \beta ,
\end{equation}
which is a Green--Naghdi type III equation \cite{greennaghdi1991re-examination,greennaghdi1993thermoelasticity} in terms of the reciprocal temperature and its time integral, the thermal displacement $\chi$. The Green--Naghdi type II equation, without dissipation, is the case $\ehlaelso=0$, and the Fourier law is the case $\ehlamasodik=0$. In \cite{somogyfoki2025thermodynamics} only the type II equation appears, because the direct Fourier term $\ehlaelso\partial_x\beta$ is absent from the $(q,Q)$ theory. For $\ehlaelso=0$ the complete rate equation, including the factor $(1+\tau_Y\partial_t)$ of the decoupled tensorial variable, is
\begin{equation}\label{quintanilla_P1}
    (1+\tau_Y\partial_t)\big(\dot q - \kappa_e\partial_x\beta\big) = 0,
    \qquad\text{i.e.}\qquad
    \tau_Y\ddot q + \dot q - \kappa_e\left(\tau_Y\partial_x\dot\beta + \partial_x\beta\right) = 0,
\end{equation}
the degenerate Quintanilla equation (79)--(80) of \cite{somogyfoki2025thermodynamics}.

The Moore--Gibson--Thompson (Quintanilla) heat conduction law is
\begin{equation}\label{MGT_eq}
    \tau\ddot q + \dot q = -\kappa^*\nabla\theta - \kappa\nabla\dot\theta,
\end{equation}
with a thermal displacement variable \cite{quintanilla2019moore}. The parent equation, normalized as
\begin{equation}\label{normalized_parent_MGT}
    \tau u_{ttt}+u_{tt}-c^2\Delta u-b\Delta u_t=0,
\end{equation}
is exponentially stable if the parameter $\gamma=1-\tau c^2/b$ is positive, it is conservative if $\gamma=0$ and it has exponentially growing solutions if $\gamma<0$ \cite{kaltenbacher2011wellposedness,conti2020thermoelasticity,pellicer2020uniqueness}. Combined with the energy balance, the Moore--Gibson--Thompson law gives this equation for the temperature with $c^2=\kappa^*/c_h$ and $b=\kappa/c_h$, where $c_h$ is the volumetric heat capacity, hence $\gamma=(\kappa-\tau\kappa^*)/\kappa$. The degenerate equation \eqref{quintanilla_P1} has $\kappa = \tau\kappa^*$ identically, i.e. $\gamma=0$: the degeneracy of the Quintanilla equation in the $(q,Q)$ theory is exactly its critical case. With the Fourier channel, the equation and its expansion become
\begin{align}
    (1+\tau_Y\partial_t)(\dot q - \kappa_e\partial_x\beta - \ehlaelso\partial_x\dot\beta)=0, \\
   \tau_Y\ddot q+\dot q = \kappa_e\partial_x\beta + (\ehlaelso+\tau_Y\kappa_e)\partial_x\dot\beta + \tau_Y\ehlaelso\partial_x\ddot\beta,
\end{align}
which contains the Moore--Gibson--Thompson terms with $\kappa-\tau\kappa^* = \ehlaelso>0$, and an additional second time derivative of the force. The thermodynamic condition $\ehlaelso\ge0$ is therefore the counterpart of the stability threshold of the Moore--Gibson--Thompson equation, in agreement with the thermodynamic restriction $\kappa>\tau\xi$ found in \cite{giorgi2024modeling} for the Quintanilla model. The nondegenerate Moore--Gibson--Thompson equation itself, with three independent coefficients and without the second time derivative of the force, is not obtained as a heat flux equation in the present framework, for the same reason as the nondegenerate Burgers equation: the tensorial variable does not provide a second temporal channel.
Therefore, in the degenerate case, the thermodynamic conditions reproduce the stability threshold and the thermodynamic restriction established in the literature.

On the level of the temperature equation the nondegenerate equation is a member of the family. If the tensorial variable is not decoupled, $\delta:=\ehkamasodik-\ehlahatodik\neq0$, then in the local limit with $\ehlaelso=0$ the equations \eqref{GN_qy}--\eqref{GN_Y} give
\begin{equation}\label{MGT_q}
    \tau_Y\ddot q+\dot q-\frac{\delta^2}{m\ehkanegyedik}\,\partial_{xx}q=\kappa_e(1+\tau_Y\partial_t)\partial_x\beta,
\end{equation}
a heat flux equation with four coefficients and three parameters, the general Quintanilla equation (78) of \cite{somogyfoki2025thermodynamics}, and on the solutions of the energy balance
\begin{equation}\label{MGT_T}
    \tau_Y\ddot q+\dot q = \kappa_e\,\partial_x\beta + \Big(\tau_Y\kappa_e+\frac{\rho c_vT_0^2\,\delta^2}{m\,\ehkanegyedik}\Big)\partial_x\dot\beta .
\end{equation}
This is the Moore--Gibson--Thompson law \eqref{MGT_eq} with three independent coefficients and, in the same identification as above, with $\kappa-\tau\kappa^*=\rho c_vT_0^2\,\delta^2/(m\ehkanegyedik)\ge0$: its stability threshold is a consequence of the Second Law.

\subsection{The $(q,Q)$ theory as a special case}\label{sec:ballistic}
Let the heat be conducted exclusively by the vectorial internal variable, $\ehlaelso=0$ (hence $\ehlanegyedik=-\ehlamasodik$), and let $Y$ not enter the heat flux directly, $\ehlaharmadik=\ehlahetedik=0$. Then $q=q_y=-\ehlamasodik y$, $\lth=\ly=\ehlamasodik^2/\ehlaotodik$, $\tym=\lym=\lYm=0$ and $\Khc=-\lth\ell_Y^2$. The rate equation \eqref{final_rate_eq_with_coeffs} becomes
\begin{equation}\label{ballistic_eq}
    \Big[\big(1+\tau_Y\partial_t-\ell_Y^2\partial_{xx}\big)\big(1+\tau_y\partial_t-\ell_y^2\partial_{xx}\big) - a_ya_Y\partial_{xx}\Big] q = \lth\left(1+\tau_Y\partial_t-\ell_Y^2\partial_{xx}\right)\partial_x\beta .
\end{equation}
This is exactly the structure of the rate equation (31)--(32) of \cite{somogyfoki2025thermodynamics}, where $q$ and $Q$ were the state variables. $l_{q\mathrm{mod}}^2 = l_q^2+a_qa_Q$ there corresponds to $\ell_y^2+a_ya_Y$ here. Therefore, the previous theory is recovered as the special case in which the internal variable $y$ is proportional to the heat flux, as stated in Proposition \ref{prop:channels} with $\ehlaelso=0$. Its hyperbolic member, $\ell_y=\ell_Y=0$, is the ballistic-conductive system \eqref{ballistic_conductive_eq} of Section \ref{sec:ET}.  Moreover, if $a_ya_Y=0$ holds, the factor $(1+\tau_Y\partial_t-\ell_Y^2\partial_{xx})$ drops out, and the Guyer--Krumhansl equation is obtained (exactly if $a_Y=0$; if only $a_y=0$, up to the decaying free solution of the tensorial variable).

\subsection{The hyperconductivity term and heterogeneous materials}\label{sec:Khc}

The coefficient $\Khc$ of the third-order spatial derivative of the reciprocal temperature in \eqref{final_rate_eq_with_coeffs} is of indefinite sign. In the family $\ehlaharmadik=\ehlahetedik=0$ it is given by \eqref{r_def}: it is negative if $\ell_y^2+a_ya_Y\ge0$, and it vanishes only for a strong symmetric $y$--$Y$ cross-coupling, $a_ya_Y=-\ell_y^2-\ell_Y^2\lth/\ehlaelso$, where the forcing term $\partial_{xxx}\beta$ is absent while the diffusion terms of the left hand side are present. We do not consider this a separate physical regime.

The term is more interesting in the local limit with $\ehlaharmadik\neq0$, where the Second Law enforces $\ehlahetedik=-\ehlaharmadik$. For $a=0$ the hyperconductivity is $\Khc = -\lth\lYm = -\ehlaharmadik^2/\ehkanegyedik<0$, and the rate equation \eqref{quintanilla_eq} reads
\begin{equation}\label{kovacs_structure}
    (1+\tau_y\partial_t)(1+\tau_Y\partial_t)\,q = \lth(1+\tau_Y\partial_t)(1+\tym\partial_t)\,\partial_x\beta - \frac{\ehlaharmadik^2}{\ehkanegyedik}\,(1+\tau_y\partial_t)\,\partial_{xxx}\beta .
\end{equation}
For processes that are slow compared with the relaxation of the tensorial variable, $|\tau_Y\partial_t|\ll1$, the factor $(1+\tau_Y\partial_t)$ can be replaced by one (this is a reduction in the sense that the limit $\tau_Y\to0$ itself would require $M=0$), and eq.~\eqref{kovacs_structure} becomes a Jeffreys equation with an additional third-order spatial derivative of the temperature,
\begin{equation}\label{kovacs_limit}
    (1+\tau_y\partial_t)\,q = \lth(1+\tym\partial_t)\,\partial_x\beta + \frac{\ehlaharmadik^2}{\ehkanegyedik T_0^2}\,(1+\tau_y\partial_t)\,\partial_{xxx}T ,
\end{equation}
where $\partial_x\beta\approx-\partial_xT/T_0^2$ was used in the last term. The equation has no counterpart in \cite{somogyfoki2025thermodynamics}, where the heat flux is a state variable and does not depend on the gradient of the tensorial variable. The effective equation of two-phase heterogeneous materials derived by volume averaging in \cite{kovacs2026origin}, eq.~(52) there, is
\begin{equation}
    \tau_q\dot q + q = -k_{\mathrm{eff}}\nabla T - k_{\mathrm{eff}}\tau_T\nabla\dot T + \mathcal{D}\nabla\Delta T
\end{equation}
with a positive coefficient $\mathcal{D}$ of the third derivative; its positivity is a consequence of the admissibility condition of the nonlocal length scale, eq.~(62) there. It is noted there that such a term is hidden in EIT and in the internal variable theory. In this framework, on the level of the heat flux equation, the source of the term is the tensorial internal variable that enters the heat flux and is driven by the temperature gradient, $\ehlaharmadik\neq0$, and the sign of its coefficient is positive as a consequence of the Second Law, through the antisymmetry $\ehlahetedik=-\ehlaharmadik$ of the local limit, eq.~\eqref{kovacs_limit}. On the level of the temperature equation, a term of the same form, with the positive coefficient $\lth\lym/T_0^2=\ehlaelso\ehkaelso/(\ehlaotodik T_0^2)$, is present already in the Guyer--Krumhansl--Jeffreys equation \eqref{GKJ_temperature}, without the tensorial variable. We remark that the two-temperature model, from which the equation of \cite{kovacs2026origin} is derived, is itself a member of the present family: the difference of the temperatures of the two components is a scalar internal variable, which takes the place of $Y$ in one spatial dimension, the vectorial variable is decoupled ($\ehlamasodik=\ehlanegyedik=0$, $a_y=a_Y=0$), the cross-coupling is symmetric, as $\ehlaharmadik=\ehlahetedik$, and the admissibility condition, eq.~(62) there, is the condition $\LamAC>0$ of \eqref{PD_lambda}. In this member, it is this condition, and not the antisymmetry of the local limit, that fixes the sign of the third-order term. In the linear approximation the entropy current of the model, the sum of the classical entropy currents of the components and, for a nonlocal heat exchange, of the interfacial term of \cite{kovacs2026origin}, has the form \eqref{dyn_eos1d}, with a Ny\'iri multiplier that is linear in the gradients, as in \eqref{soe_5}. In this sense, the third-order term belongs to the internal variable theory.

The difference between \eqref{kovacs_limit} and eq.~(52) of \cite{kovacs2026origin} is the retardation factor $(1+\tau_y\partial_t)$ of the last term in \eqref{kovacs_limit}, the two equations coincide if the retardation factor of the third-derivative term is neglected. The correspondence of the coefficients is not detailed here. The final form of the equation of \cite{kovacs2026origin} contains no Guyer--Krumhansl term, because it was eliminated with the balance of internal energy, while in the heat flux equation before the elimination (eq.~(41) there), the term is present with a coefficient that is positive in the admissible range (eq.~(62) there), although its nonlocal part is negative, and the retardation time is equal to the relaxation time. On the level of the temperature equation eqs.~(41) and (52) there are equivalent, see \eqref{GKJ_temperature} and Table \ref{tab:cases}.

\section{Classification of the special cases}\label{sec:hierarchy}

\begin{table}[h!]
\centering
\footnotesize
\setlength{\tabcolsep}{4pt}
\renewcommand{\arraystretch}{1.15}
\begin{tabular}{>{\raggedright\arraybackslash\hangindent=1em\hangafter=1}p{3.7cm}>{\raggedright\arraybackslash\hangindent=1em\hangafter=1}p{3.6cm}cccc}
\toprule
 & & & \multicolumn{2}{c}{number of coefficients} & parameters \\
\cmidrule(lr){4-5}
equation & additional conditions & parameters & heat flux eq. & temperature eq. & in \cite{somogyfoki2025thermodynamics} \\
\midrule
\multicolumn{6}{l}{\textit{Fourier channel / $(q,Q)$ channel: $\ehlaharmadik=\ehlahetedik=0$}}\\[1pt]
general & -- & 7 & 11 & 8 & 6 \\
$(q,Q)$ theory \eqref{ballistic_eq} & $\ehlaelso=0$ & 6 & 8 & 7 & 6 \\
Guyer--Krumhansl--Jeffreys \eqref{GK_Jeffreys} & $a_Y=0$ & 4$^{\,a}$ & 5 & 4 & -- \\
Guyer--Krumhansl & $\ehlaelso=0$, $a_Y=0$ & 3 & 3 & 3 & 3 \\
Maxwell--Cattaneo--Vernotte & $\ehlaelso=0$, $a_Y=0$, $\ehkaelso=0$ & 2 & 2 & 2 & 2 \\
Fourier & $\ehlamasodik=\ehlanegyedik=0$ & 1 & 1 & 1 & 1$^{\,c}$ \\
\midrule
\multicolumn{6}{l}{\textit{local limit: $\ehkaelso=\ehlakilencedik=0$}}\\[1pt]
ballistic-conductive (Extended Thermodynamics) \eqref{ballistic_conductive_eq} & $\ehlaelso=\ehlaharmadik=\ehlahetedik=0$ & 4 & 5 & 4 & 4$^{\,d}$ \\
two relaxation times \eqref{quintanilla_eq} & $a=0$, $\ehlaharmadik\neq0$ & 5$^{\,b}$ & 7 & 7 & 3$^{\,d}$ (Burgers) \\
Jeffreys \eqref{jeffreys_eq} & $a=0$, $\ehlaharmadik=0$ & 3 & 3 & 3 & 2$^{\,c,d}$ \\
\midrule
\multicolumn{6}{l}{\textit{vanishing relaxation of $y$: $\ehlaotodik=0$, local limit, $\ehlaharmadik=\ehlahetedik=0$}}\\[1pt]
Moore--Gibson--Thompson type \eqref{MGT_q} & $\ehkamasodik\neq\ehlahatodik$, $\ehlaelso=0$ & 3 & 4 & 3 & 3$^{\,d,f}$ \\
Green--Naghdi III \eqref{GN_III} & $\ehkamasodik=\ehlahatodik$, $\ehlaelso>0$ & 2 & 2 & 2 & -- \\
Green--Naghdi II \eqref{quintanilla_P1} & $\ehkamasodik=\ehlahatodik$, $\ehlaelso=0$ & 1 & 1 & 1 & 2$^{\,d,e}$ (Quintanilla) \\
\midrule
\multicolumn{6}{l}{\textit{reduction: slow tensorial variable, $|\tau_Y\partial_t|\ll1$}}\\[1pt]
Jeffreys with $\partial_{xxx}T$ \eqref{kovacs_limit} & local limit, $a=0$, $\ehlaharmadik\neq0$ & 4 & 5 & 5 & -- \\
\bottomrule
\end{tabular}

\smallskip
\begin{minipage}{\linewidth}\footnotesize
$^{a}$ with the lock \eqref{GKJ_lock};\quad
$^{b}$ the temporal part is factorized, eq.~\eqref{factorized_burgers};\quad
$^{c}$ a reduction there, $m\to0$;\quad
$^{d}$ degenerate there;\quad
$^{e}$ the Quintanilla equation of \cite{somogyfoki2025thermodynamics} is this equation with the common factor $(1+\tau_Y\partial_t)$ kept;\quad
$^{f}$ the general Quintanilla equation, eq.~(78) of \cite{somogyfoki2025thermodynamics}.
\end{minipage}
\caption{Special cases of the one-dimensional theory: the conditions on the thermodynamic coefficients (second column), the number of independent parameters of the resulting rate equation (third column), the number of the coefficients of the heat flux equation and of the temperature equation \eqref{temperature_eq} (fourth and fifth columns), and the number of parameters in the $(q,Q)$ theory of \cite{somogyfoki2025thermodynamics} (last column). In the columns of the present theory a common factor of both sides is cancelled when it cancels exactly, as the factor of a decoupled tensorial variable; the counts of \cite{somogyfoki2025thermodynamics} are given with the factor kept, as there, which is the origin of its degeneracies. Therefore the degenerate Quintanilla equation of \cite{somogyfoki2025thermodynamics} corresponds to the Green--Naghdi II equation here, and its Fourier and Jeffreys equations are $m\to0$ reductions.}
\label{tab:cases}
\end{table}

Table \ref{tab:cases} summarizes the special cases from the previous section. The parameter counts refer to the one-dimensional rate equation of the heat flux; the material coefficients of the three-dimensional theory are more numerous \cite{fama2021generalized}. The classification uses four criteria:
\begin{itemize}
    \item[](i) The relation of two models is either a restriction of the coefficients, which gives an exact special case, or a reduction of the state space, which gives an approximation for slow processes (Section \ref{sec:special}).
    \item[](ii) The degeneracy of an equation, the number of relations among its coefficients, is counted on the level of the heat flux equation \eqref{simple_rate_eq} and on that of the temperature equation \eqref{temperature_eq}.
    \item[](iii) The number of independent parameters is compared with that of the $(q,Q)$ theory of \cite{somogyfoki2025thermodynamics}.
    \item[](iv) The mathematical type of the linearized equations is read from the diffusion terms of the transport form \eqref{1d_transport_form}--\eqref{transport_Y} together with the energy balance: the reciprocal temperature diffuses if $\ehlaelso>0$, the vectorial internal variable if $\ehkaelso>0$, and the tensorial one if $\ehlakilencedik>0$. The equations are parabolic if all three fields diffuse, hyperbolic--parabolic if some of them do, and hyperbolic if none of them does. The tensorial variable always relaxes, $\ehkanegyedik>0$, and the vectorial one if $\ehlaotodik>0$, that is, except in the family of Section \ref{sec:GN}.
\end{itemize}

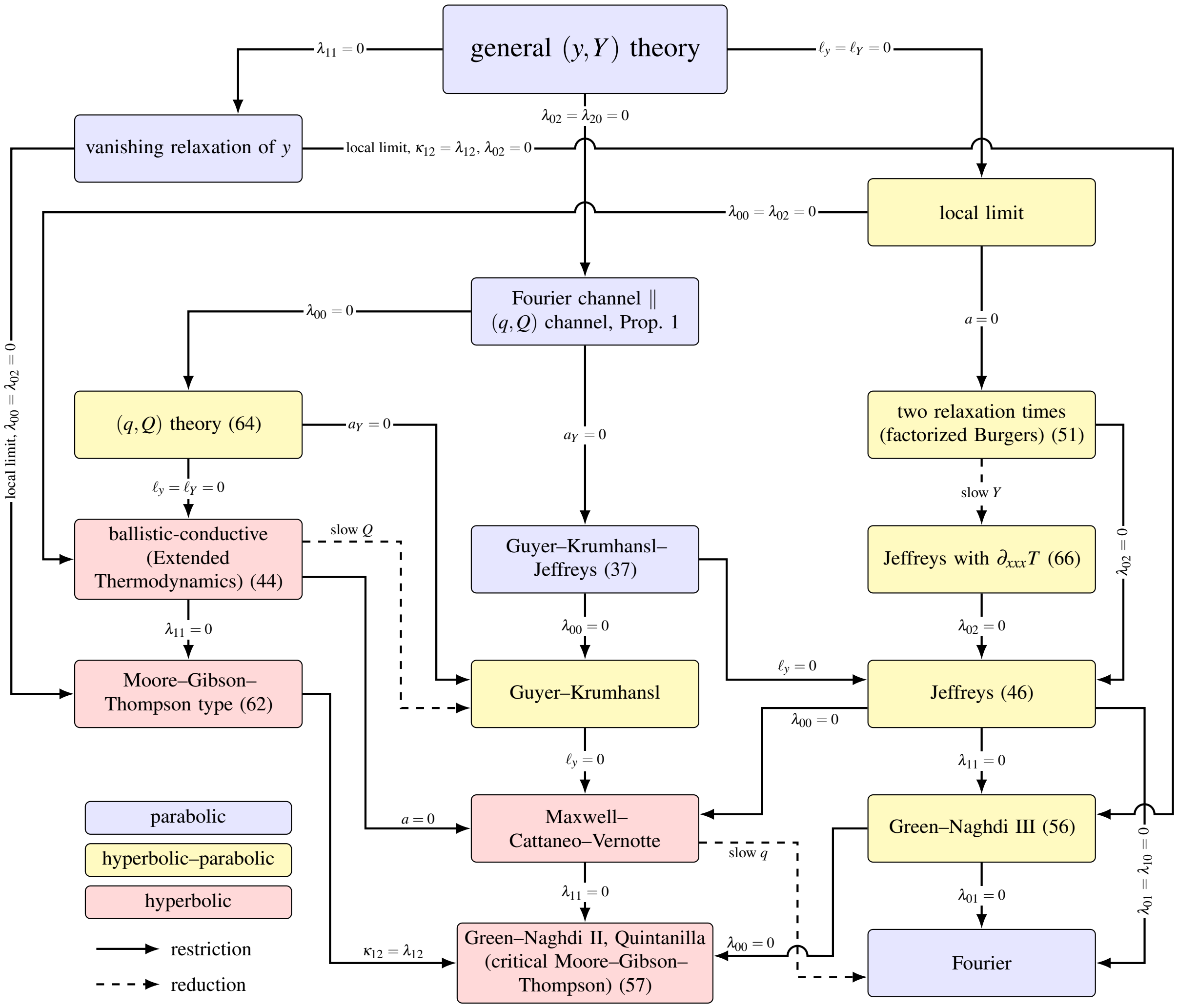
\begin{figure}[!htbp]
\centering
\begin{tikzpicture}[
  scale=0.96, every node/.style={transform shape},
  cbox/.style={draw, rounded corners=2pt, align=center, font=\scriptsize, inner sep=3pt, text width=3.0cm, minimum height=0.95cm},
  par/.style={cbox, fill=blue!10},
  hp/.style={cbox, fill=yellow!30},
  hyp/.style={cbox, fill=red!15},
  marg/.style={hyp, dashed, thick},
  ex/.style={-{Latex[length=2mm]}, thick},
  ap/.style={-{Latex[length=2mm]}, thick, dashed},
  el/.style={midway, fill=white, inner sep=1pt, font=\tiny},
  la/.style={midway, above, inner sep=1.5pt, font=\tiny, align=center},
  lb/.style={midway, below, inner sep=1.5pt, font=\tiny, align=center},
  hop/.style={start angle=0, end angle=180, radius=0.14}
]
% ---------------- nodes: simpler equations are lower ----------------
% general members
\node[par, text width=3.8cm, minimum height=1.25cm, font=\small] (G) at (0,0.7) {general $(y,Y)$ theory};
\node[par] (C)  at (-5.6,-0.7)   {vanishing relaxation of $y$};
\node[hp]  (E)  at (5.6,-1.6)    {local limit};
\node[par] (A)  at (0,-3.0)      {Fourier channel $\parallel$ $(q,Q)$ channel, Prop.~\ref{prop:channels}};
% six and five parameters
\node[hp]  (A1) at (-5.6,-4.6)   {$(q,Q)$ theory \eqref{ballistic_eq}};
\node[hp]  (E1) at (5.6,-4.6)    {two relaxation times (factorized Burgers) \eqref{quintanilla_eq}};
% four parameters
\node[hyp] (H9) at (-5.6,-6.5)   {ballistic-conductive\\(Extended\\Thermodynamics) \eqref{ballistic_conductive_eq}};
\node[par] (A2) at (0,-6.5)      {Guyer--Krumhansl--Jeffreys \eqref{GK_Jeffreys}};
\node[hp]  (K)  at (5.6,-6.5)    {Jeffreys with $\partial_{xxx}T$ \eqref{kovacs_limit}};
% three parameters
\node[hyp] (M)  at (-5.6,-8.4)   {Moore--Gibson--Thompson type \eqref{MGT_q}};
\node[hp]  (GK) at (0,-8.4)      {Guyer--Krumhansl};
\node[hp]  (J)  at (5.6,-8.4)    {Jeffreys \eqref{jeffreys_eq}};
% two parameters
\node[hyp] (MCV) at (0,-10.3)    {Maxwell--Cattaneo--Vernotte};
\node[hp]  (C1) at (5.6,-10.3)   {Green--Naghdi III \eqref{GN_III}};
% one parameter
\node[hyp, text width=3.4cm] (C2) at (0,-12.2) {Green--Naghdi II, Quintanilla\\(critical Moore--Gibson--\\Thompson) \eqref{quintanilla_P1}};
\node[par] (F)  at (5.6,-12.2)   {Fourier};
% ---------------- auxiliary connection points ----------------
\coordinate (Cn)   at ($(C.north)+(0.7,0)$);
\coordinate (GKw1) at ($(GK.west)+(0,0.2)$);    \coordinate (GKw2) at ($(GK.west)+(0,-0.2)$);
\coordinate (H9e1) at ($(H9.east)+(0,0.25)$);   \coordinate (H9e2) at ($(H9.east)+(0,-0.25)$);
\coordinate (MCVe1) at ($(MCV.east)+(0,0.2)$);  \coordinate (MCVe2) at ($(MCV.east)+(0,-0.2)$);
\coordinate (Jw1)  at ($(J.west)+(0,0.2)$);     \coordinate (Jw2)  at ($(J.west)+(0,-0.2)$);
\coordinate (Je1)  at ($(J.east)+(0,0.2)$);     \coordinate (Je2)  at ($(J.east)+(0,-0.2)$);
\coordinate (C1e)  at ($(C1.east)+(0,0.2)$);    \coordinate (C2e)  at ($(C2.east)+(0,0.1)$);
\coordinate (Fw)   at ($(F.west)+(0,-0.2)$);
% crossings (the horizontal arrow is bridged over the vertical one)
\coordinate (X1) at (G.south |- C.east);      % vanishing relaxation -> Green--Naghdi III  over  general -> Fourier channel
\coordinate (X2) at (G.south |- E.west);      % local limit -> ballistic-conductive        over  general -> Fourier channel
\coordinate (X3) at (E.north |- C.east);      % vanishing relaxation -> Green--Naghdi III  over  general -> local limit
\coordinate (X4) at (7.9,0 |- C1e);           % vanishing relaxation -> Green--Naghdi III  over  Jeffreys -> Fourier
\coordinate (X5) at (3.0,0 |- C2e);           % Green--Naghdi III -> Green--Naghdi II      over  Maxwell--Cattaneo--Vernotte -> Fourier
% ---------------- restrictions ----------------
% from the general theory
\draw[ex] (G.west) -| node[el, pos=0.25]{$\ehlaotodik=0$} (Cn);
\draw[ex] (G.south) -- node[el, pos=0.12]{$\ehlaharmadik=\ehlahetedik=0$} (A.north);
\draw[ex] (G.east) -| node[el, pos=0.25]{$\ell_y=\ell_Y=0$} (E.north);
% middle chain
\draw[ex] (A.south) -- node[el]{$a_Y=0$} (A2.north);
\draw[ex] (A2.south) -- node[el]{$\ehlaelso=0$} (GK.north);
\draw[ex] (GK.south) -- node[el]{$\ell_y=0$} (MCV.north);
\draw[ex] (MCV.south) -- node[el]{$\ehlaotodik=0$} (C2.north);
% left chain
\draw[ex] (A.west) -| node[el, pos=0.25]{$\ehlaelso=0$} (A1.north);
\draw[ex] (A1.south) -- node[el]{$\ell_y=\ell_Y=0$} (H9.north);
\draw[ex] (H9.south) -- node[el]{$\ehlaotodik=0$} (M.north);
% right chain
\draw[ex] (E.south) -- node[el]{$a=0$} (E1.north);
\draw[ex] (K.south) -- node[el]{$\ehlaharmadik=0$} (J.north);
\draw[ex] (J.south) -- node[el]{$\ehlaotodik=0$} (C1.north);
\draw[ex] (C1.south) -- node[el]{$\ehlamasodik=0$} (F.north);
% from the left chain to the middle chain
\draw[ex] (A1.east) -| node[el, pos=0.25]{$a_Y=0$} (-2.1,0 |- GKw1) -- (GKw1);
\draw[ex] (H9e2) -| (-3.1,0 |- MCV.west) -- node[la]{$a=0$} (MCV.west);
\draw[ex] (M.east) -| (-3.6,0 |- C2.west) -- node[la]{$\ehkamasodik=\ehlahatodik$} (C2.west);
% between the middle chain and the right chain
\draw[ex] (A2.east) -| (2.0,0 |- Jw1) -- node[la]{$\ell_y=0$} (Jw1);
\draw[ex] (Jw2) -| node[lb, pos=0.25]{$\ehlaelso=0$} (2.5,0 |- MCVe1) -- (MCVe1);
\draw[ex] (C1.west) -| (3.5,0 |- C2e) -- ($(X5)+(0.14,0)$) arc[hop] -- node[la]{$\ehlaelso=0$} (C2e);
% bypasses in the right chain
\draw[ex] (E1.east) -| node[el, pos=0.75, rotate=90]{$\ehlaharmadik=0$} (7.6,0 |- Je1) -- (Je1);
\draw[ex] (Je2) -| node[el, pos=0.82, rotate=90]{$\ehlamasodik=\ehlanegyedik=0$} (7.9,0 |- F.east) -- (F.east);
% local limit -> ballistic-conductive
\draw[ex] (E.west) -- node[el, pos=0.35]{$\ehlaelso=\ehlaharmadik=0$} ($(X2)+(0.14,0)$) arc[hop] -- (-7.65,0 |- E.west) |- (H9.west);
% vanishing relaxation of the vectorial variable
\draw[ex] (C.west) -- (-8.1,0 |- C.west) -- node[el, rotate=90]{local limit, $\ehlaelso=\ehlaharmadik=0$} (-8.1,0 |- M.west) -- (M.west);
\draw[ex] (C.east) -- node[el]{local limit, $\ehkamasodik=\ehlahatodik$, $\ehlaharmadik=0$} ($(X1)+(-0.14,0)$) arc[start angle=180, end angle=0, radius=0.14] -- ($(X3)+(-0.14,0)$) arc[start angle=180, end angle=0, radius=0.14] -- (8.3,0 |- C.east) -- (8.3,0 |- C1e) -- ($(X4)+(0.14,0)$) arc[hop] -- (C1e);
% ---------------- reductions ----------------
\draw[ap] (E1.south) -- node[el]{slow $Y$} (K.north);
\draw[ap] (H9e1) -| node[la, pos=0.25]{slow $Q$} (-2.6,0 |- GKw2) -- (GKw2);
\draw[ap] (MCVe2) -| node[lb, pos=0.25]{slow $q$} (3.0,0 |- Fw) -- (Fw);
% ---------------- legend ----------------
\node[par, text width=2.7cm, minimum height=0pt] (l1) at (-5.6,-10.15) {parabolic};
\node[hp, text width=2.7cm, minimum height=0pt, below=1.2mm of l1] (l2) {hyperbolic--parabolic};
\node[hyp, text width=2.7cm, minimum height=0pt, below=1.2mm of l2] (l3) {hyperbolic};
\draw[ex] (-6.9,-12.0) -- (-6.0,-12.0) node[right, font=\scriptsize]{restriction};
\draw[ap] (-6.9,-12.5) -- (-6.0,-12.5) node[right, font=\scriptsize]{reduction};
\end{tikzpicture}
\caption{Relations of the special cases of the one-dimensional theory. Solid arrows: exact restrictions of the thermodynamic coefficients. Dashed arrows: reductions of the state space. Where a horizontal arrow is bridged over a vertical one, the two are not connected. Simpler equations are placed lower: the last four rows contain the equations with four, three, two and one independent parameters (Table \ref{tab:cases}). The mathematical type refers to the linearized equations with the remaining coefficients positive: parabolic if all fields diffuse, hyperbolic--parabolic if some of the diffusion coefficients vanish, hyperbolic if all of them vanish (Section \ref{sec:hierarchy}). The ballistic-conductive system is the Extended Thermodynamics member of the local limit, $\ehlaelso=\ehlaharmadik=\ehlahetedik=0$, Section \ref{sec:ET}; its member $\ehlaotodik=0$ is the Moore--Gibson--Thompson type node, named after its temperature equation \eqref{MGT_T}. Cf. Figure 2 of \cite{somogyfoki2025thermodynamics}.}
\label{fig:cases}
\end{figure}
The degeneracy of an equation, the number of relations among its coefficients, is counted on two levels (Section \ref{sec:rateform}): for the heat flux equation, as in \cite{somogyfoki2025thermodynamics} and in the previous sections, and for the temperature equation \eqref{temperature_eq}, which is the level of the measured temperature histories. The counts differ only if the heat flux equation contains spatial derivatives of the heat flux, which the energy balance turns into retardation terms. Then the number of relations decreases on the temperature level: from one to zero for the Guyer--Krumhansl--Jeffreys equation (Section \ref{sec:GKJ}) and for the ballistic-conductive equation (Section \ref{sec:ET}), from two to one for the $(q,Q)$ theory, and from one to zero for the Moore--Gibson--Thompson type equation \eqref{MGT_q} of Section \ref{sec:GN}, whose temperature equation is \eqref{MGT_T}. The equations without spatial derivatives of the heat flux, the Jeffreys equation, the equation with two relaxation times and the Green--Naghdi equations, have the same degeneracy on both levels. The counts are given in the fourth and fifth columns of Table \ref{tab:cases}.

Figure \ref{fig:cases} shows the relations of the special cases of Table \ref{tab:cases}. A solid arrow is a restriction of the coefficients, a dashed arrow is a reduction of the state space, that is, an approximation for slow processes, in which an internal variable is slaved to the other fields. The colours show the mathematical type of the linearized equations, as defined above. The diagram shows both directions mentioned in the Introduction: the hyperbolic members are obtained from the parabolic family by restrictions, and parabolic equations are obtained from the hyperbolic ones only by reductions, e.g. the Guyer--Krumhansl equation is an exact member of the family, and it is also the reduction of the ballistic-conductive system. The members $\ehlaotodik=0$ of the Jeffreys, of the Maxwell--Cattaneo--Vernotte and of the ballistic-conductive equations are the Green--Naghdi III, the Green--Naghdi II and the Moore--Gibson--Thompson type equations, respectively, and the Maxwell--Cattaneo--Vernotte equation is the member $a=0$ of the ballistic-conductive system.

\section{Discussion}\label{sec:discussion}

Heat conduction equations beyond the Fourier law were introduced one by one, empirically, by analogy or from particular mechanisms: the Maxwell--Cattaneo--Vernotte and the Guyer--Krumhansl equations from kinetic theory \cite{cattaneo1948sulla,guyer1966solution,guyer1966thermal,muller1998rational,jou1992extended}, the Jeffreys equation by analogy with viscoelastic fluids \cite{joseph1989heat}, the dual-phase-lag equations as expansions of a delayed response, the Jeffreys equation with a third-order spatial derivative from the averaging of heterogeneous materials \cite{kovacs2026origin}, and many other equations from further particular ideas \cite{joseph1989heat,joseph1990addendum}. The derivation of this paper uses none of these mechanisms, only the Second Law in a given state space. This is the content of universality \cite{van2012universality}: the form of the equations and the restrictions on their coefficients do not depend on the mechanism, and several mechanisms may lead to the same equation. For example, a Jeffreys type temperature equation is obtained both from the two-temperature model of heterogeneous materials \cite{kovacs2026origin} and from mixtures of parallel conduction channels \cite{giorgi2024modeling}; both are realized in the present family, with a scalar and with a vectorial internal variable, respectively (Sections \ref{sec:Khc} and \ref{sec:jeffreys}). From this point of view, the reason for the universality is clear: universal assumptions lead to universal consequences. As long as microstructural conditions or requirements are not part of the theory, the consequences are universal; a microstructure determines the values and the possible symmetries of the coefficients, not the form of the equations.

The general internal variable theory unifies heat conduction equations that are usually treated separately. The Fourier, Maxwell--Cattaneo--Vernotte, Guyer--Krumhansl, Jeffreys, Green--Naghdi, Quintanilla (Moore--Gibson--Thompson) type, Burgers type and ballistic-conductive equations are members of one family, obtained by restrictions of one conductivity matrix (Table \ref{tab:cases}, Figure \ref{fig:cases}). The unification makes relations visible that are hardly seen when the equations are investigated one by one: which equations are restrictions of each other and which are related only by a reduction of the state space; that the hyperbolic theories are restrictions of the parabolic family; that the heat flux is the sum of a direct Fourier channel and of an internal variable channel; and which coefficients can be independent. The degeneracies are properties of the family and not of the individual equations, and the way of their resolution has appeared: the direct Fourier channel resolves the degeneracy of the Jeffreys equation, the degeneracy of the Guyer--Krumhansl--Jeffreys equation exists only on the level of the heat flux equation and disappears on the level of the temperature equation, and nondegenerate Burgers and Moore--Gibson--Thompson type heat flux equations require a second vectorial internal variable, while on the level of the temperature equation they are members of the family.

A general model of this kind is also a tool for experiments, mainly through the recognition of the hierarchical structure. The pattern is the Fourier resonance of the Guyer--Krumhansl equation \cite{both2016deviation}, called hierarchical resonance in \cite{VanEta15a}. Its temperature equation,
\begin{equation}\label{fourier_resonance}
    \tau\,\partial_t\Big(\partial_tT-\frac{\ell^2}{\tau}\,\partial_{xx}T\Big) + \big(\partial_tT-\alpha\,\partial_{xx}T\big) = 0 ,
\end{equation}
is a hierarchy of two Fourier equations \cite{VanEta15a}, where $\alpha$ is the thermal diffusivity. If the two diffusivities coincide, $\ell^2=\alpha\tau$, the solutions of the Fourier equation are solutions of \eqref{fourier_resonance} as well; the deviation from the Fourier behaviour is determined by the detuning of the two diffusivities, and this is how over-diffusive heat conduction was identified in room temperature heat pulse experiments on heterogeneous materials \cite{both2016deviation,van2017guyer,fulop2018emergence}. The rate equation \eqref{final_rate_eq_with_coeffs} shows the same pattern in general: the operators of its two sides are built from the same relaxation--diffusion factors, see \eqref{hierarchical} and Proposition \ref{prop:channels}, the temperature equation is a hierarchy of Fourier type operators, and the measurable deviations from the Fourier law are governed by a few detuning parameters, e.g. by $r-1$ and by the ratios of the diffusivities of the levels. The count on the level of the temperature equation (Table \ref{tab:cases}) shows which combinations of the coefficients can be identified from temperature histories, and which ones require the measurement of the heat flux or the variation of the boundary conditions. A model that contains the candidate equations as special cases replaces the comparison of unrelated fits by the estimation of a few parameters of one family.

The results on the degeneracy of the heat conduction equations derived in the thermodynamic framework are the following. The conjecture of \cite{somogyfoki2025thermodynamics} is confirmed only in part. If the tensorial variable does not enter the heat flux directly, the theory is the superposition of a direct Fourier channel and of the $(q,Q)$ theory, with one additional parameter, the splitting of the Fourier conductivity. The additional channel resolves the degeneracy of the Jeffreys equation and gives the Guyer--Krumhansl--Jeffreys equation, whose retardation terms are locked in the heat flux equation but not in the temperature equation; it does not resolve the degeneracy of the Burgers and Quintanilla type heat flux equations, because their temporal structure is inherited from the internal variable channel. The reason is the tensorial order: in isotropic materials the tensorial variable enters the heat flux only through its divergence, therefore it generates spatial structure, the nonlocal forcing $\lYm$ and the hyperconductivity $\Khc$, and not a second relaxation channel. On the level of the temperature equation these degeneracies disappear: the ballistic-conductive equation is a Burgers type equation, and the family $\ehlaotodik=0$ contains a Moore--Gibson--Thompson type equation, both with independent coefficients, eqs.~\eqref{burgers_T} and \eqref{MGT_T}, and the stability threshold of the latter follows from the Second Law. Nondegenerate Burgers and Moore--Gibson--Thompson type heat flux equations require a second vectorial internal variable, in agreement with the mixture interpretation of these equations by Giorgi, Morro and Zullo \cite{giorgi2024modeling}, where the linear second-order equation is obtained from a Fourier and two Maxwell--Cattaneo--Vernotte components. This is the natural continuation of the present work, together with the three-dimensional theory, where the representation theorems of isotropic tensors give further couplings \cite{fama2021generalized}.

Three particular observations may be useful for the modelling of non-Fourier heat conduction. First, the ratio of the relaxation and retardation times of the Jeffreys equation is determined by the symmetric and antisymmetric parts of the cross-coupling of the heat flux and the internal variable: Onsager reciprocity gives the over-diffusive regime $\tym\ge\tau_y$ and Casimir reciprocity the opposite one. The latter regime appears in the literature for mixtures of parallel conduction channels \cite{giorgi2024modeling}; the over-diffusive behaviour of heterogeneous materials \cite{kovacs2026origin} belongs to the temperature equation and originates from a nonlocal term of the heat flux equation (Section \ref{sec:Khc}); the unphysical properties of the fundamental solutions of the Jeffreys type equations \cite{rukolaine2013local,rukolaine2014unphysical} are consequences of the violation of the maximum principle; whether the diffusive terms $\ell_y$, $\ell_Y$ of the present theory remove them is to be checked separately. Second, the degenerate Quintanilla equation of the $(q,Q)$ theory is the critical case of the stability threshold of the Moore--Gibson--Thompson equation; the thermodynamic condition for the direct Fourier conductivity, $\ehlaelso\ge0$, is the counterpart of the threshold $\kappa\ge\tau\kappa^*$, and it coincides with the thermodynamic restriction of \cite{giorgi2024modeling}. In the dual-phase-lag models of second order in the relaxation time the thermodynamic restrictions and the stability conditions are known not to coincide \cite{quintanilla2006note,quintanilla2007qualitative,amendola2016second,fabrizio2017stability}; whether those models can be embedded in the present family is not investigated here. Third, the third-order spatial derivative of the temperature found in the effective equation of heterogeneous materials \cite{kovacs2026origin} is present in the internal variable theory, with a positive coefficient enforced by the Second Law, when the tensorial internal variable enters the heat flux and is driven by the temperature gradient; on the level of the temperature equation it is present already in the Guyer--Krumhansl--Jeffreys equation, without the tensorial variable (Section \ref{sec:Khc}).

The internal variables have no a priori microscopic interpretation here, therefore neither the Onsager nor the Casimir reciprocity is implied, and the regime of a given material is an experimental question. To our knowledge, in room temperature heat pulse experiments only the over-diffusive, Guyer--Krumhansl type deviation from the Fourier law has been identified \cite{both2016deviation,van2017guyer,fulop2018emergence}. We are not aware of an undisputed observation of the under-diffusive regime, which, within the Guyer--Krumhansl--Jeffreys family, would indicate the dominance of the antisymmetric part of the cross-coupling, that is, the violation of the Onsager reciprocity. Experiments that can distinguish the members of the family are needed.

The large number of equations that are members of the family shows that the construction with the Ny\'iri multipliers is rather general: in one spatial dimension, for a local entropy density and linear constitutive functions of second order, it is the general solution of the entropy inequality (see the remark in Section \ref{sec:background}). Mechanism-based derivations may lead to more restricted forms \cite{kovacs2026origin}. In such cases it may be worth exploring the universal thermodynamic background as well, because stability and boundary conditions can hardly be analysed from the microstructure alone; for example, the sign of the hyperconductivity term is not fixed in the general family (Section \ref{sec:Khc}), it follows from an admissibility condition in the effective equation of heterogeneous materials \cite{kovacs2026origin}, which is one of the conditions \eqref{PD_lambda} here, and in the local limit of the present theory it is fixed by the Second Law. %kCikk 2.

The family, however, is not complete. Weak nonlocality has two basic forms. Here the entropy density is local and the entropy current is extended; in the other form the thermodynamic potential itself depends on the gradients of the state variables, e.g. the internal energy on the gradient of the entropy \cite{forest2008hypertemperature}. The heat conduction equations constructed in the second way are not considered here. The two forms can be combined. We remark, without the details, that in this way the lock \eqref{GKJ_lock} of the Guyer--Krumhansl--Jeffreys equation is resolved, already with an entropy density that depends on the gradient of the vectorial internal variable, and we conjecture that the other degeneracies of spatial origin can be resolved in the same way. We also remark that the temporal factorization of the Burgers and Moore--Gibson--Thompson type heat flux equations, however, is not affected by any spatial nonlocality: by the reflection symmetry the part of the rate equation without spatial derivatives always contains the relaxation factor of the tensorial variable on both sides, therefore a second vectorial internal variable is necessary. %The proofs will be published separately. KC2 - 2. kis cikk

The construction is related to, but different from, Rational Extended Thermodynamics \cite{muller1998rational}. The hyperbolic theories are restrictions of the parabolic family, where, with vanishing diffusion coefficients, the antisymmetry of the cross-couplings is a consequence of the Second Law, while the parabolic members, e.g. the Guyer--Krumhansl equation, are exact here and are obtained only by reductions in the hyperbolic framework. There the balance structure is postulated, therefore, with the fields $(e,q,Q)$, the hierarchical structure and the related degeneracies of the heat flux equation cannot be eliminated: the heat flux is a field with its own balance, and a direct Fourier channel, which resolves the degeneracy of the Jeffreys equation here, is excluded (Section \ref{sec:jeffreys}). On the level of the temperature equation the degeneracy of the ballistic-conductive equation disappears there as well (Section \ref{sec:ET}).

Finally, the limitations and the open questions. The classification was obtained for rigid conductors, in one spatial dimension, with linear constitutive functions and constant coefficients, with an entropy density that is quadratic in the internal variables and independent of the gradients, and with one vectorial and one tensorial internal variable. These assumptions are not essential for the construction, but the classification is established only within them. A gradient-dependent entropy density, a second vectorial internal variable and three spatial dimensions lead beyond the family, and it is open which of the present results remain valid there. The boundary conditions of the weakly nonlocal equations are not discussed here; their physical identification is open \cite{szucs2020open,szucs2024investigating}, but the flux role of the Nyíri multipliers makes them natural candidates for boundary conditions: in the balance-like evolution equations they are the fluxes of the internal variables, and their products with the internal variables give the nonclassical part of the entropy current. %For example, in the two-temperature model with a local heat exchange between the components the multiplier is proportional to $C_\beta q_\alpha-C_\alpha q_\beta$, where $q_\alpha$, $q_\beta$ are the heat fluxes and $C_\alpha$, $C_\beta$ the heat capacities of the components, therefore its boundary value fixes the partition of the boundary heat flux between them, a known ambiguity of that model \cite{kovacs2026origin}.

The form of the equations in itself is not the whole theory: the three-dimensional structure, the boundary conditions and the experimental identification of the coefficients determine the physical content of the named models, and the connections of Table \ref{tab:cases} and of Figure \ref{fig:cases} should be treated as guiding analogies. Thermodynamic compatibility was used here only through the restrictions that it imposes on the coefficients. We have observed that the thermodynamic restrictions coincide with the known stability thresholds. This supports the hypothesis of \emph{fundamental dynamic stability} \cite{somogyfoki2025thermodynamics}, which is based on the idea that thermodynamics is a theory of stability \cite{matolcsi2005ordinary,haddad2019dynamical,van2023toward}. Whether these restrictions ensure the stability of the homogeneous equilibrium of the general theory and of its special cases, including those with a semidefinite conductivity matrix, as they do in the $(q,Q)$ theory \cite{van2026thermodynamic}, will be investigated in a forthcoming work.

\appendix

\section{Transport and rate forms}\label{appendix_forms}
\subsection{Derivation of the general rate form}\label{appendix_rateform}

The coefficients are constant, therefore the differential operators commute and can be treated algebraically. The evolution equations \eqref{transport_y}--\eqref{transport_Y} form the linear system
\begin{equation}
    \begin{pmatrix}
        m\partial_t + \ehlaotodik - \ehkaelso\partial_{xx} & (\ehkamasodik-\ehlahatodik)\partial_x \\
        (\ehlanyolcadik-\ehkaharmadik)\partial_x & M\partial_t + \ehkanegyedik - \ehlakilencedik\partial_{xx}
    \end{pmatrix}
    \begin{pmatrix} y \\ Y \end{pmatrix}
    =
    \begin{pmatrix} \ehlanegyedik \\ \ehlahetedik\partial_x \end{pmatrix}\partial_x\beta .
\end{equation}
Let $\mathcal{D}$ denote the determinant of the operator matrix,
\begin{equation}
    \mathcal{D} = \big(m\partial_t + \ehlaotodik - \ehkaelso\partial_{xx}\big)\big(M\partial_t + \ehkanegyedik - \ehlakilencedik\partial_{xx}\big) - (\ehkamasodik-\ehlahatodik)(\ehlanyolcadik-\ehkaharmadik)\partial_{xx}.
\end{equation}
Cramer's rule gives
\begin{align}
    \mathcal{D}\,y &= \Big[\ehlanegyedik\big(M\partial_t + \ehkanegyedik - \ehlakilencedik\partial_{xx}\big) - \ehlahetedik(\ehkamasodik-\ehlahatodik)\partial_{xx}\Big]\partial_x\beta, \label{cramer_y}\\
    \mathcal{D}\,Y &= \partial_x\Big[\ehlahetedik\big(m\partial_t + \ehlaotodik - \ehkaelso\partial_{xx}\big) - \ehlanegyedik(\ehlanyolcadik-\ehkaharmadik)\Big]\partial_x\beta .\label{cramer_Y}
\end{align}
Applying $\mathcal{D}$ to the constitutive equation \eqref{1d_transport_form}, $\mathcal{D}q = \ehlaelso\mathcal{D}\partial_x\beta - \ehlamasodik\mathcal{D}y + \ehlaharmadik\partial_x\mathcal{D}Y$, and collecting the terms, one obtains $\mathcal{D}q = \mathcal{N}\partial_x\beta$, i.e. the rate form \eqref{1d_rate_form}.

Explicitly, the rate form \eqref{simple_rate_eq} of the heat flux reads
\begin{equation}\label{1d_rate_form}
    \begin{aligned}
    &\Big[ Mm\,\partial_{tt} + (M\ehlaotodik + m\ehkanegyedik)\,\partial_t - (M\ehkaelso + m\ehlakilencedik)\,\partial_t\partial_{xx} - Z\,\partial_{xx} + \ehkaelso\ehlakilencedik\,\partial_{xxxx} + \ehkanegyedik\ehlaotodik \Big]\, q = \\
    &\Big[ Mm\ehlaelso\,\partial_{tt} + \big(M(\ehlaelso\ehlaotodik-\ehlamasodik\ehlanegyedik) + m\ehkanegyedik\ehlaelso\big)\,\partial_t
      - \big(M\ehkaelso\ehlaelso + m(\ehlaelso\ehlakilencedik-\ehlaharmadik\ehlahetedik)\big)\,\partial_t\partial_{xx} \\
    &\quad - \Xi\,\partial_{xx} + \ehkaelso(\ehlaelso\ehlakilencedik-\ehlaharmadik\ehlahetedik)\,\partial_{xxxx} + \ehkanegyedik(\ehlaelso\ehlaotodik-\ehlamasodik\ehlanegyedik) \Big]\, \partial_x\beta,
    \end{aligned}
\end{equation}
where
\begin{align}
    Z &= \ehkaelso\ehkanegyedik + \ehlaotodik\ehlakilencedik - (\ehkamasodik-\ehlahatodik)(\ehkaharmadik-\ehlanyolcadik), \text{ and} \label{Z_def}\\
    \Xi &= \ehkaelso\ehkanegyedik\ehlaelso - \ehkamasodik\ehkaharmadik\ehlaelso + \ehkamasodik\ehlaelso\ehlanyolcadik - \ehkamasodik\ehlamasodik\ehlahetedik + \ehkaharmadik\ehlaelso\ehlahatodik - \ehkaharmadik\ehlaharmadik\ehlanegyedik \nonumber\\
    &\quad + \ehlaelso\ehlaotodik\ehlakilencedik - \ehlaelso\ehlahatodik\ehlanyolcadik - \ehlamasodik\ehlanegyedik\ehlakilencedik + \ehlamasodik\ehlahatodik\ehlahetedik + \ehlaharmadik\ehlanegyedik\ehlanyolcadik - \ehlaharmadik\ehlaotodik\ehlahetedik. \label{Xi_def}
\end{align}
The operators act on $q$ and $\partial_x\beta$, respectively; the operator of the left hand side is $\mathcal{D}$ and the one of the right hand side is $\mathcal{N}$.

\subsection{Bound on the coupling product $a_ya_Y$}\label{appendix_aybound}
With the symmetric and antisymmetric parts $w:=\ks-\lsBC$ and $v:=\ka-\laBC$ of the $y$--$Y$ cross-couplings one has $(\ehkamasodik-\ehlahatodik)(\ehlanyolcadik-\ehkaharmadik)=v^2-w^2$, and the conditions $K>0$ and $\LamBC>0$ give $|w|\le|\ks|+|\lsBC|<\sqrt{\ehkaelso\ehkanegyedik}+\sqrt{\ehlaotodik\ehlakilencedik}$, as in Step 2 of the proof of \cite{van2026thermodynamic}. Therefore, with the definitions of $a_y$, $a_Y$, $\ell_y$ and $\ell_Y$ in Section \ref{sec:physcoeff},
\begin{equation*}
    a_ya_Y = \frac{v^2-w^2}{\ehlaotodik\ehkanegyedik} > -\frac{\big(\sqrt{\ehkaelso\ehkanegyedik}+\sqrt{\ehlaotodik\ehlakilencedik}\big)^2}{\ehlaotodik\ehkanegyedik} = -\left(\ell_y+\ell_Y\right)^2,
\end{equation*}
which is \eqref{ayaY_bound}. The bound is sharp: for $v=0$, $\lsAB=\lsAC=0$ and $\ks\to\sqrt{\ehkaelso\ehkanegyedik}$, $\lsBC\to-\sqrt{\ehlaotodik\ehlakilencedik}$, that is, $K\to0^+$ and $\LamBC\to0^+$, the product $a_ya_Y$ tends to $-(\ell_y+\ell_Y)^2$. With $\lsAB=\lsAC=0$ the determinant of $\Lams$ remains positive along the sequence.

\subsection{Proof of Proposition \ref{prop:channels} in Section \ref{sec:channels}}\label{appendix_channels}
Let $\ehlaharmadik=\ehlahetedik=0$. Multiplying \eqref{y_phys} by $-\ehlamasodik$ and using $q_y=-\ehlamasodik y$, $Q=-\ehlamasodik Y$ gives \eqref{qy_eq}, with the right hand side $-\ehlamasodik\ehlanegyedik/\ehlaotodik\,\partial_x\beta = \ly\partial_x\beta$. Multiplying \eqref{Y_phys} by $-\ehlamasodik$ gives \eqref{Q_eq}. The constitutive equation \eqref{1d_transport_form} is $q=\ehlaelso\partial_x\beta+q_y$. For the rate form, \eqref{cramer_y} with $\ehlahetedik=0$ gives
\begin{align}
    \mathcal{D}y &= \ehlanegyedik(M\partial_t+\ehkanegyedik-\ehlakilencedik\partial_{xx})\partial_x\beta, \qquad\text{hence}\\
    \mathcal{D}q &= \ehlaelso\mathcal{D}\partial_x\beta - \ehlamasodik\ehlanegyedik\big(M\partial_t+\ehkanegyedik-\ehlakilencedik\partial_{xx}\big)\partial_x\beta ,
\end{align}
which, after division by $\ehkanegyedik\ehlaotodik$, gives back \eqref{channel_rate}. Comparing its coefficients with those of \eqref{final_rate_eq_with_coeffs} gives \eqref{r_def}, since
\begin{itemize}
    \item the coefficient of $\partial_t$ on the right hand side is $\ehlaelso(\tau_y+\tau_Y)+\ly\tau_Y = \lth\tau_Y+\ehlaelso\tau_y$, i.e. $\tym=r\tau_y$;
    \item the coefficient of $\partial_{tt}$ is $\ehlaelso\tau_y\tau_Y = \lth\tym\tau_Y$;
    \item the coefficient of $\partial_t\partial_{xx}$ is $-\ehlaelso(\tau_y\ell_Y^2+\tau_Y\ell_y^2) = -\lth(\tau_y\lYm+\tau_Y\lym)$, because the channel term has no mixed derivative, with $\lym=r\ell_y^2$, $\lYm=r\ell_Y^2$;
    \item the coefficient of $\partial_{xx}$ is $-\ehlaelso(\ell_y^2+\ell_Y^2+a_ya_Y)-\ly\ell_Y^2 = \Khc$; and
    \item the coefficient of $\partial_{xxxx}$ is $\ehlaelso\ell_y^2\ell_Y^2 = \lth\ell_y^2\lYm$.
\end{itemize}

\subsection{Coefficients counted in Table \ref{tab:cases}}\label{appendix_counts}

Throughout our analyses, the coefficient of $q$ is normalized to one; in the family $\ehlaotodik=0$, where $q$ itself does not appear, the coefficient of $\dot q$. On the level of the temperature equation \eqref{temperature_eq} the spatial derivatives of the heat flux are replaced by $\partial_{xx}q=C\,\partial_t\partial_x\beta$, where $C:=\rho c_vT_0^2$, and the coefficients of the same derivative of $\partial_x\beta$ are merged. A common factor of both sides is cancelled when it cancels exactly. GKJ, GN and MGT abbreviate Guyer--Krumhansl--Jeffreys, Green--Naghdi and Moore--Gibson--Thompson.
\begin{center}
\footnotesize
\setlength{\tabcolsep}{3pt}
\begin{tabular}{>{\raggedright\arraybackslash}p{3.0cm}>{\raggedright\arraybackslash}p{6.4cm}>{\raggedright\arraybackslash}p{6.4cm}}
\toprule
equation & coefficients of the heat flux equation & coefficients of the temperature equation \\
\midrule
Fourier & $\lth$ & $\lth$ \\
MCV & $\tau_y$, $\lth$ & $\tau_y$, $\lth$ \\
GK & $\tau_y$, $\ell_y^2$, $\lth$ & $\tau_y$, $\lth$, $C\ell_y^2$ \\
GKJ & $\tau_y$, $\ell_y^2$, $\lth$, $\lth\tym$, $\lth\lym$ & $\tau_y$, $\lth$, $\lth\tau_T$, $\lth\lym$ \\
Jeffreys & $\tau_y$, $\lth$, $\lth\tym$ & the same \\
two relaxation times & $\tau_y\tau_Y$, $\tau_y+\tau_Y$, $\lth$, $\lth(\tau_Y+\tym)$, $\lth\tym\tau_Y$, $\lth\lYm$, $\lth\lYm\tau_y$ & the same \\
$(q,Q)$ theory & $\tau_y\tau_Y$, $\tau_y+\tau_Y$, $\tau_y\ell_Y^2+\tau_Y\ell_y^2$, $\ell_y^2+\ell_Y^2+a_ya_Y$, $\ell_y^2\ell_Y^2$, $\lth$, $\lth\tau_Y$, $\lth\ell_Y^2$ & $\tau_y\tau_Y$, $\tau_y+\tau_Y$, $\lth$, $\lth\tau_Y+C(\ell_y^2+\ell_Y^2+a_ya_Y)$, $C(\tau_y\ell_Y^2+\tau_Y\ell_y^2)$, $\lth\ell_Y^2$, $C\ell_y^2\ell_Y^2$ \\
ballistic-conductive & $\tau_y\tau_Y$, $\tau_y+\tau_Y$, $a^2$, $\lth$, $\lth\tau_Y$ & $\tau_y\tau_Y$, $\tau_y+\tau_Y$, $\lth$, $\lth\tau_Y+Ca^2$ \\
general $\ehlaharmadik,\ehlahetedik=0$ & $\tau_y\tau_Y$, $\tau_y+\tau_Y$, $\tau_y\ell_Y^2+\tau_Y\ell_y^2$, $\ell_y^2+\ell_Y^2+a_ya_Y$, $\ell_y^2\ell_Y^2$, $\lth$, $\lth(\tau_Y+\tym)$, $\lth\tym\tau_Y$, $\lth(\tau_y\lYm+\tau_Y\lym)$, $\Khc$, $\lth\ell_y^2\lYm$ & $\tau_y\tau_Y$, $\tau_y+\tau_Y$, $\lth$, $\lth(\tau_Y+\tym)+C(\ell_y^2+\ell_Y^2+a_ya_Y)$, $\lth\tym\tau_Y+C(\tau_y\ell_Y^2+\tau_Y\ell_y^2)$, $\lth(\tau_y\lYm+\tau_Y\lym)+C\ell_y^2\ell_Y^2$, $\Khc$, $\lth\ell_y^2\lYm$ \\
%% [INDOK v1.5] Új sor: a Moore--Gibson--Thompson-típusú egyenlet, (MGT_q) és (MGT_T).
MGT type & $\tau_Y$, $\delta^2/(m\ehkanegyedik)$, $\kappa_e$, $\kappa_e\tau_Y$ & $\tau_Y$, $\kappa_e$, $\kappa_e\tau_Y+C\delta^2/(m\ehkanegyedik)$ \\
GN III & $\kappa_e$, $\ehlaelso$ & the same \\
GN II & $\kappa_e$ & the same \\
Jeffreys with $\partial_{xxx}T$ & $\tau_y$, $\lth$, $\lth\tym$, $\ehlaharmadik^2/\ehkanegyedik$, $\tau_y\ehlaharmadik^2/\ehkanegyedik$ & the same \\
\bottomrule
\end{tabular}
\end{center}
The number of independent parameters is that of the physical coefficients of the given case in Table \ref{tab:cases}; e.g. the Guyer--Krumhansl--Jeffreys equation has the four parameters $\lth$, $r$, $\tau_y$, $\ell_y^2$, and the ballistic-conductive equation the four parameters $\tau_y$, $\tau_Y$, $a^2$, $\lth$.

\bibliography{biblio}

\end{document}